\pdfoutput=1
\documentclass[11pt]{article}
\usepackage[font=libertinus,citestyle=numeric]{kurbanlab}
\usepackage{needspace}
\DeclareAffiliation{tamu}{Department of Electrical and Computer Engineering, Texas A\&M University, College Station, Texas, USA}
\DeclareAffiliation{tamuq}{Department of Electrical and Computer Engineering, Texas A\&M University at Qatar, Doha, Qatar}
\DeclareAffiliation{ankara}{Department of Prosthetics and Orthotics, Ankara University, Ankara, Turkey}
\DeclareAffiliation{hbku}{College of Science and Engineering, Hamad Bin Khalifa University, Doha, Qatar}

\newcommand{\method}{TUCIP}
\newcommand{\methodk}[1]{\method{}\textsubscript{#1}}
\newcommand{\angstrom}{\mbox{\normalfont\AA}}
\makeatletter
\newenvironment{aidisclosure}{\KIL@back{AI Disclosure Statement}}{\par\addvspace{4pt}}
\newenvironment{impactstatement}{\KIL@back{Impact Statement}}{\par\addvspace{4pt}}
\makeatother
\graphicspath{{figures/}}
\counterwithin{theorem}{section}

\crefalias{proposition}{proposition}

\providecommand{\doi}[1]{doi: \href{https://doi.org/#1}{\begingroup\urlstyle{rm}\nolinkurl{#1}\endgroup}}

\title{Tunable Unbound Clouds\\for Interatomic Potentials}
\RunningTitle{Tunable Unbound Clouds for Interatomic Potentials}
\Author[orcid=0000-0002-1458-302X]{Can Polat}{tamu}
\Author[orcid=0000-0002-7263-0234,corresponding=kurbanm@ankara.edu.tr]{Mustafa Kurban}{tamuq,ankara}
\Author[orcid=0000-0001-9069-770X]{Erchin Serpedin}{tamu}
\Author[orcid=0000-0003-3142-2866,corresponding=hkurban@hbku.edu.qa]{Hasan Kurban}{hbku}

\CodeURL{https://github.com/KurbanIntelligenceLab/TUCIP}

\begin{document}
\maketitle

\begin{abstract}
Molecular interactions arise from extended electron distributions, yet point-atom potentials typically model local bonding and long-range interactions separately. We introduce \textbf{\method{}} (\emph{Tunable Unbound Clouds for Interatomic Potentials}), a conservative $O(3)$-equivariant potential that learns both from energies and forces alone. Each atom anchors one anisotropic Gaussian cloud and carries $k$ mobile valence clouds whose shared geometry determines local overlap, electrostatic screening, and dispersion. With one mobile cloud per atom, \method{} achieves state-of-the-art energy and force accuracy across molecular and protein benchmarks. A linear probe of the frozen model shows that retaining the learned cloud positions reduces dipole error on unseen molecules by $15.5\%$ relative to placing the same charges on the nuclei. With only the anchored clouds, \method{} evaluates energies and forces for a $2{,}002$-atom solvated protein using less than $5$~GiB of memory on a single consumer GPU.
\end{abstract}
\printkeywords

\section{Introduction}
\label{sec:intro}

Molecular dynamics requires repeated conservative force evaluations $\mathbf{F} = -\nabla_{\mathbf{R}} E$ that resolve both directional bonding and long-range interactions \citep{unke2021chemrev}. Local equivariant potentials encode nuclear neighborhoods via point-atom descriptors \citep{schutt2021painn,batzner2022nequip,batatia2022mace}, achieving strong short-range accuracy when interactions remain inside a fixed radial cutoff.

Capturing nonlocal coupling beyond that cutoff remains difficult within a single representation. Existing nonlocal potentials attach separate point-charge, reciprocal-space, or attention modules \citep{unke2021spookynet,frank2024so3krates} that often depend on fixed screening widths, dipole labels, or chemical fragmentation, whereas explicit density models capture 3D spatial extent using grids or density supervision rather than fast conservative forces \citep{grisafi2019density,elsborg2025electra}.

Gaussian basis functions admit closed-form molecular integrals \citep{boys1950gto}, and floating Gaussian orbitals let centers shift off the nuclei \citep{frost1967fsgo}. Together they identify a unified grid-free primitive: rotating an elongated cloud changes neighbor overlap at fixed separation, while displacing a charged cloud shifts the dipole. How much does each degree of freedom contribute when learned solely from energies and forces?

\textbf{Our approach.} We introduce \method{} (\emph{Tunable Unbound Clouds for Interatomic Potentials}), an exact $O(3)$-equivariant conservative potential trained on energies and forces alone (\cref{fig:mechanism}). In \methodk{$k$}, each atom carries one Gaussian cloud anchored at its nucleus and $k$ mobile valence clouds, with $k=1$ by default.
\begin{enumerate}
  \item \emph{Shared cloud geometry.} Local message passing updates the cloud centers and widths that govern electrostatic screening and dispersion between distant atoms.
  \item \emph{Data-efficient generalization.} Using just $2.8\%$ of the QM7-X training frames, \methodk{1} surpasses all six force baselines on both known and unseen molecules.
  \item \emph{Intermolecular transfer.} A single frozen potential captures how interaction energies change with molecular separation and orientation, including the non-additive contribution of a third molecule.
  \item \emph{Efficient long-range interactions.} We evaluate all interatomic cloud pairs in blocks, keeping memory use for the long-range sum linear in the number of clouds. On ubiquitin, including over three million cloud pairs adds just $0.7\%$ to \methodk{1}'s evaluation time.
\end{enumerate}

\section{Related Work}
\label{sec:related}

\paragraph{Local Equivariant Point-Atom Potentials}
Local potentials expand interatomic neighborhoods using radial distance filters \citep{schutt2018schnet} or directional vector-scalar interactions \citep{tholke2022torchmdnet,wang2024visnet}. Angular features can arise from local tensor environments \citep{musaelian2023allegro}, equivariant graph attention \citep{liao2023equiformer,liao2024equiformerv2}, or couplings of up to five atoms \citep{wang2023quinnet}. CliffordIP encodes bond directions and reaction planes using multivector products \citep{polat2026cliffordip}. Independently of body order, direct force prediction as in EScAIP \citep{qu2024escaip} avoids differentiating a scalar energy, trading exact curl-free force conservation for single-pass speed.

\paragraph{Long-Range Interactions and Spatial Charge Representations}
Nonlocal potentials differ in what interacts and how spatial extent is represented. Fourth-generation potentials equilibrate atomic charges self-consistently \citep{ko2021fourth}, SpookyNet supervises point charges on reference dipoles \citep{unke2021spookynet}, and SO3krates passes nonlocal Euclidean attention \citep{frank2024so3krates}. Reciprocal-space extensions couple point descriptors to Ewald or mesh solvers, including Ewald message passing \citep{kosmala2023ewald}, differentiable PME \citep{loche2025torchpme}, SOG-Net \citep{ji2025sognet}, and latent Ewald summation (LES; \citep{cheng2025les,king2025charges,kim2025maceles}) with neutrality-projected pLES \citep{ibrahim2026ples}, whereas Equiformer-LSRM groups BRICS fragments \citep{degen2008brics,li2024lsrm}. Off-center primitives target other supervision regimes: DCM-net fits electrostatic potentials \citep{boittier2026dcmnet}, while Gaussian expansions \citep{grisafi2019density} and floating-orbital ELECTRA \citep{elsborg2025electra} fit 3D electron densities without conservative force differentiation.

\method{} builds on closed-form Gaussian overlap and $\operatorname{erf}$-Coulomb integrals \citep{boys1950gto,frost1967fsgo}, learning exact $O(3)$-equivariant ellipsoidal covariances and mobile valence centers end to end from $(E, \mathbf{F})$ alone so local bonding and global electrostatics and dispersion share one geometry, removing separate grids, dipole heads, or fragmentation rules for one portable molecular-to-biomolecular architecture.

\Needspace{6\baselineskip}
\section{The \method{} Architecture}
\label{sec:method}

\textbf{Problem formulation.} Given nuclear coordinates $\mathbf{R}\in\mathbb{R}^{N\times3}$ and atomic numbers $\mathbf{Z}\in\mathbb{Z}_+^N$, we seek an energy $E(\mathbf{R},\mathbf{Z})$ that captures directional bonding and long-range interactions through a shared geometry. In \method{}, overlap between neighboring Gaussian clouds guides local message passing. Messages reshape the clouds and shift mobile centers, changing the overlap in the next block. The final centers and widths govern electrostatics and dispersion across the molecule. Differentiating $E$ gives conservative forces $\mathbf{F}=-\nabla_{\mathbf{R}}E$.

\begin{figure}[!htbp]
  \centering
  \includegraphics[width=0.945\linewidth]{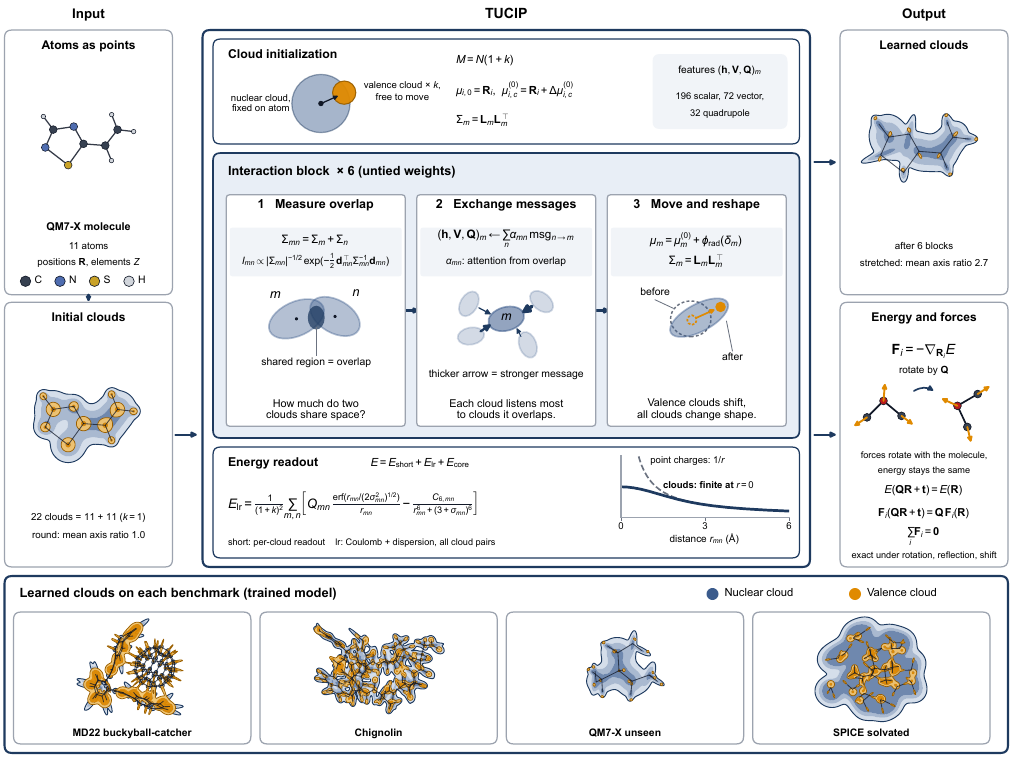}
  \caption{\textbf{Shared cloud geometry connects local overlap and screened global interactions.} Top: architecture flow from nuclear points to learned anisotropic nuclear and mobile valence clouds across six interaction blocks ($I_{mn}$ is the first component of $\mathcal{I}_{\mathrm{ovlp}}$; $\boldsymbol{\delta}_m$ precedes radial squashing; readout inset uses unit charges, $\sigma_{mn}=1\;\angstrom{}$). Bottom: learned clouds on one conformation per benchmark, rendered as summed projected Gaussian contours at $0.55$ and $0.36$ of fitted widths (capped at $2.2\;\angstrom{}$). Single-atom, interaction-step, and rotation drawings are schematic.}
  \label{fig:mechanism}
\end{figure}

\subsection{Representing Atoms as Gaussian Clouds}

A cloud anchored at $\boldsymbol{\mu}_{i,0}=\mathbf{R}_i$ preserves nuclear positions for stiff covalent interactions. Mobile valence clouds can shift toward bond centers or lone pairs and capture local polarization. For each atom $i$, we initialize $k\geq0$ mobile clouds at $\boldsymbol{\mu}_{i,c}^{(0)}=\mathbf{R}_i+\Delta\boldsymbol{\mu}_{i,c}^{(0)}$ for $c=1,\dots,k$, giving $M=N(1+k)$ anisotropic Gaussians $\mathcal{N}(\boldsymbol{\mu}_m,\boldsymbol{\Sigma}_m)$ in total. In \cref{fig:mechanism}, \methodk{1} pairs each nuclear cloud with one mobile cloud.

\textit{Position.} Nuclear neighbors within $r_{\max}=5.5\;\angstrom{}$ initialize scalar ($\mathbf{h}_m$, $0^+$), polar vector ($\mathbf{V}_m$, $1^-$), and symmetric traceless quadrupole ($\mathbf{Q}_m$, $2^+$) features and the valence shifts. To keep each center near its nucleus without favoring a direction, we bound predicted shifts $\mathbf{v}$ with a radial gate,
\begin{equation}
  \phi_{\mathrm{rad}}(\mathbf{v}; r_{\mathrm{cap}}) = r_{\mathrm{cap}} \frac{\tanh\!\big(\sqrt{\|\mathbf{v}\|_2^2 + \varepsilon_{\mathrm{rad}}^2}\big)}{\sqrt{\|\mathbf{v}\|_2^2 + \varepsilon_{\mathrm{rad}}^2}}\,\mathbf{v},
  \label{eq:radial_squash}
\end{equation}
where $r_{\mathrm{cap}}$ bounds the shift. The gate in \cref{eq:radial_squash} commutes with rotations and reflections and has an isotropic Jacobian at the origin.

\textit{Shape.} Vector and quadrupole features deform a spherical profile along learned directions. We construct $\boldsymbol{\Sigma}_m=\mathbf{L}_m\mathbf{L}_m^\top\in\mathbb{R}^{3\times3}$ from a symmetric $O(3)$-equivariant factor
\begin{equation}
  \mathbf{L}_m = s_{\mathrm{iso},m}\mathbf{I}_3 + \sum_{c=1}^{24} \gamma_{\mathrm{v},m,c}\,\tilde{\mathbf{v}}_{m,c}\tilde{\mathbf{v}}_{m,c}^\top + \sum_{c=1}^{32} \gamma_{\mathrm{q},m,c}\,\tilde{\mathbf{Q}}_{m,c},
  \label{eq:spd_cov}
\end{equation}
where $s_{\mathrm{iso},m}$ sets the isotropic width. This gives a positive-semidefinite covariance. Setting both gates $\gamma_{\mathrm{v}}$ and $\gamma_{\mathrm{q}}$ to zero in \cref{eq:spd_cov} recovers $\boldsymbol{\Sigma}_m=s_{\mathrm{iso},m}^2\mathbf{I}_3$.

\subsection{Learning Cloud Geometry through Local Interactions}

Rotating an elongated cloud can change its overlap with a neighbor at fixed separation. Each of $L=6$ independently parameterized blocks uses this orientation signal.

\textit{Measure overlap.} For neighboring clouds $m,n$, we encode overlap with and without normalization, log volume, each cloud's extent along the pair direction, and their mutual alignment. We use the displacement $\mathbf{d}_{mn}=\boldsymbol{\mu}_m-\boldsymbol{\mu}_n$, the softened direction $\tilde{\mathbf{u}}_{mn}=\mathbf{d}_{mn}/\sqrt{\|\mathbf{d}_{mn}\|_2^2+r_{0,mn}^2}$, and the covariance sum $\boldsymbol{\Sigma}_{mn}=\boldsymbol{\Sigma}_m+\boldsymbol{\Sigma}_n$. To keep the calculation finite even for singular covariances, we use $D(\mathbf{S})=\max(\det\mathbf{S},10^{-8})$ and $\mathbf{A}(\mathbf{S})=\operatorname{adj}(\mathbf{S})/D(\mathbf{S})$. The six invariants are
\begin{equation}
  \begin{aligned}
    \mathcal{I}_{\mathrm{ovlp}}(m, n) = \Big(&
    (2\pi)^{-\frac{3}{2}} D_{mn}^{-\frac{1}{2}}e^{-\frac{1}{2}M_{mn}^2},\;
    e^{-\frac{1}{2}M_{mn}^2},\\
    &\tfrac{1}{10}\log D_{mn},\;
    \tilde{\mathbf{u}}_{mn}^\top\boldsymbol{\Sigma}_m\tilde{\mathbf{u}}_{mn},\\
    &\tilde{\mathbf{u}}_{mn}^\top\boldsymbol{\Sigma}_n\tilde{\mathbf{u}}_{mn},\;
    \tfrac{1}{10}\operatorname{tr}(\boldsymbol{\Sigma}_m \boldsymbol{\Sigma}_n)\Big),
  \end{aligned}
  \label{eq:overlap}
\end{equation}
where $D_{mn}=D(\boldsymbol{\Sigma}_{mn})$ and $M_{mn}^2=\mathbf{d}_{mn}^\top\mathbf{A}(\boldsymbol{\Sigma}_{mn})\mathbf{d}_{mn}$. The first term in \cref{eq:overlap} equals the exact Gaussian overlap when $\det\boldsymbol{\Sigma}_{mn}\geq10^{-8}$.

\textit{Exchange messages.} Each directed edge $(m\to n)$ retains scalars $\mathbf{w}_{mn}^{(\ell)}\in\mathbb{R}^{64}$ and polar vectors $\mathbf{B}_{mn}^{(\ell)}\in\mathbb{R}^{3\times16}$. Four-head channel-coupled Cartesian cross-attention combines this state with overlap, three- and four-body features, and an eight-shell radial-angular basis to weight scalar, vector, and quadrupole messages. A $C^3$ envelope enforces the cutoff $r_{\max}$.

\textit{Move and reshape.} We use the updated features to reshape each cloud and $\phi_{\mathrm{rad}}$ to displace mobile centers from their initial positions. Nuclear centers stay fixed. The next block recomputes overlap. Scalar nonlinearities gate vectors and tensors. Bias-free non-scalar projections and equivariant RMS normalization per irreducible representation preserve $O(3)$ symmetry.

\subsection{From Cloud Geometry to Energy and Forces}

\textit{Local energy.} Each block reads out changes in scalar features $\mathbf{h}_m^{(\ell)}-\mathbf{h}_m^{(\ell-1)}$, smoothed multipole norms, and cloud geometry $(\operatorname{tr}\boldsymbol{\Sigma}_m,\log D(\boldsymbol{\Sigma}_m),\|\boldsymbol{\mu}_m-\boldsymbol{\mu}_m^{(0)}\|_2^2)$. We sum these contributions and a final per-cloud readout, dividing by $1+k$ so $E_{\mathrm{short}}$ scales with atom count.

\textit{Long-range interactions.} Local overlap uses the full covariance. Electrostatics and dispersion \citep{grimme2011d3bj} use the final separation $r_{mn}=\|\boldsymbol{\mu}_m^{(L)}-\boldsymbol{\mu}_n^{(L)}\|_2$ and a scalar variance $\sigma_m^2=\tfrac13\operatorname{tr}\boldsymbol{\Sigma}_m^{(L)}$ per cloud. The combined variance $\sigma_{mn}^2=\sigma_m^2+\sigma_n^2$ controls screening and damping.

From the final scalar states we predict $C_{\mathrm{lr}}=16$ channels of latent charges and positive dispersion roots without dipole supervision or fragmentation. For a graph $b$ with $N_b$ atoms, we center charges over its full set $\mathcal{M}_b$ of $M_b=N_b(1+k)$ clouds,
\[
  \begin{aligned}
   \tilde{q}_{m,c} &= \left(q_{m,c}-\frac{1}{M_b}\sum_{n\in\mathcal{M}_b}q_{n,c}\right)\big/\sqrt{C_{\mathrm{lr}}},\\
   c_{6,m,c}^{1/2} &= \operatorname{softplus}(\tilde{c}_{m,c})/\sqrt{C_{\mathrm{lr}}}.
  \end{aligned}
\]
Each charge channel is neutral, $\sum_{m\in\mathcal{M}_b}\tilde q_{m,c}=0$.

Positive weights combine the channels into two multi-rank couplings,
\[
  \begin{aligned}
    Q_{mn} &= \textstyle\sum_{c=1}^{16} w_{\mathrm{elec},c}\tilde q_{m,c}\tilde q_{n,c},\\
    C_{6,mn} &= \textstyle\sum_{c=1}^{16} w_{\mathrm{disp},c}c_{6,m,c}^{1/2}c_{6,n,c}^{1/2}.
  \end{aligned}
\]
Let $\mathcal{P}_{\mathrm{inter}}$ contain all cloud pairs $\{m,n\}$ with $m<n$ and distinct parent atoms $A(m)\ne A(n)$. We sum their contributions without a distance cutoff,
\begin{equation}
  \begin{aligned}
    E_{\mathrm{lr}} = \frac{1}{(1{+}k)^2}\!\sum_{\{m,n\}\in\mathcal{P}_{\mathrm{inter}}}\!\bigg[
    &Q_{mn}\frac{\operatorname{erf}(r_{mn}/\sqrt{2\sigma_{mn}^2})}{r_{mn}} \\
    &- \frac{C_{6,mn}}{r_{mn}^6 + (3 + \sigma_{mn})^6}\bigg],
  \end{aligned}
  \label{eq:long_range}
\end{equation}
where the first term is the exact Coulomb energy of two spherical Gaussians. It approaches $Q_{mn}/r_{mn}$ at long range and $Q_{mn}\sqrt{2/(\pi\sigma_{mn}^2)}$ at coincidence. Fused inference sums all $\tfrac12(1+k)^2N_b(N_b-1)$ pairs in \cref{eq:long_range} with $O(M_b^2)$ work and $O(M_b)$ memory.

\textit{Total energy.} A $C^3$-enveloped Ziegler--Biersack--Littmark repulsion $E_{\mathrm{core}}$ acts between nuclei at short range and vanishes at thermal bond lengths \citep{ziegler1985zbl,cordero2008radii}. Adding atomic references fitted by double-precision least squares on the training set gives
\begin{equation}
  \begin{aligned}
    E(\mathbf{R},\mathbf{Z}) &= \sum_{i=1}^N E_{\mathrm{ref}}(Z_i) \\
    &\quad + \sigma_F\big(E_{\mathrm{short}} + E_{\mathrm{lr}} + E_{\mathrm{core}} + \beta_N b_E\big),
  \end{aligned}
  \label{eq:total_energy}
\end{equation}
where $\sigma_F$ is the training force scale and $\beta_N b_E$ is the calibrated offset ($\beta_N=1$ for a molecular bias, $N$ for a per-atom bias). Fused sparse second-order autograd kernels differentiate \cref{eq:total_energy} to obtain $\mathbf{F}_i=-\nabla_{\mathbf{R}_i}E$.

\Needspace{9\baselineskip}
\begin{proposition}[Exact $O(3) \ltimes \mathbb{R}^3$ Conservation]
  \label{prop:o3}
  Let $(\mathbf{Q}, \mathbf{t}) \in O(3) \ltimes \mathbb{R}^3$ ($\mathbf{Q}^\top\mathbf{Q} = \mathbf{I}_3, \det\mathbf{Q} = \pm 1$) act via $\mathbf{R}_i' = \mathbf{Q}\mathbf{R}_i + \mathbf{t}$. For every $k \ge 0$ and layer $\ell \in \{0,\dots,L\}$ of \method{}, $\boldsymbol{\mu}_m^{(\ell)\prime} = \mathbf{Q}\boldsymbol{\mu}_m^{(\ell)} + \mathbf{t}$, $\boldsymbol{\Sigma}_m^{(\ell)\prime} = \mathbf{Q}\boldsymbol{\Sigma}_m^{(\ell)}\mathbf{Q}^\top$, $0^+$ scalars remain invariant, $1^-$ vectors transform by $\mathbf{Q}$, and $2^+$ quadrupoles transform by $\mathbf{Q}(\cdot)\mathbf{Q}^\top$. Consequently, $E(\mathbf{R}', \mathbf{Z}) = E(\mathbf{R}, \mathbf{Z})$. Wherever $E$ is differentiable, $\mathbf{F}_i(\mathbf{R}', \mathbf{Z}) = \mathbf{Q}\mathbf{F}_i(\mathbf{R}, \mathbf{Z})$ and $\sum_{i=1}^N \mathbf{F}_i(\mathbf{R}, \mathbf{Z}) = \mathbf{0}$.
\end{proposition}
\begin{proofsketch}
Relative displacements cancel $\mathbf{t}$, bias-free channel projections and $\phi_{\mathrm{rad}}$ commute with $\mathbf{Q}$, and symmetric root updates preserve $\mathbf{Q}\boldsymbol{\Sigma}_m\mathbf{Q}^\top$. Determinant, Mahalanobis, trace, and coupled scalar-triple-product pairs ($(\det\mathbf{Q})^2 = +1$) are $O(3)$ invariants under both proper rotations and improper reflections, making $E$ invariant and its negative nuclear gradient $\mathbf{F}_i$ equivariant and translation-neutral. Full initialization details, block equations, core repulsion, and the inductive proof appear in \cref{app:arch_proof}.
\end{proofsketch}

\section{Experiments}
\label{sec:benchmarks}

We evaluate default \methodk{1} ($\sim 5.0\;\text{M}$ active parameters, conservative forces) across five regimes, averaging three seeds on MD22, Chignolin, and full-data QM7-X and using seed $0$ on the $100$k QM7-X subset and SPICE-MACE-OFF (Sections~\ref{app:protocols_compute}, \ref{app:lr_analysis}, and~\ref{app:results} give protocols, charge analysis, and per-seed results).

\begin{figure}[!htb]
  \centering
  \includegraphics[width=\linewidth]{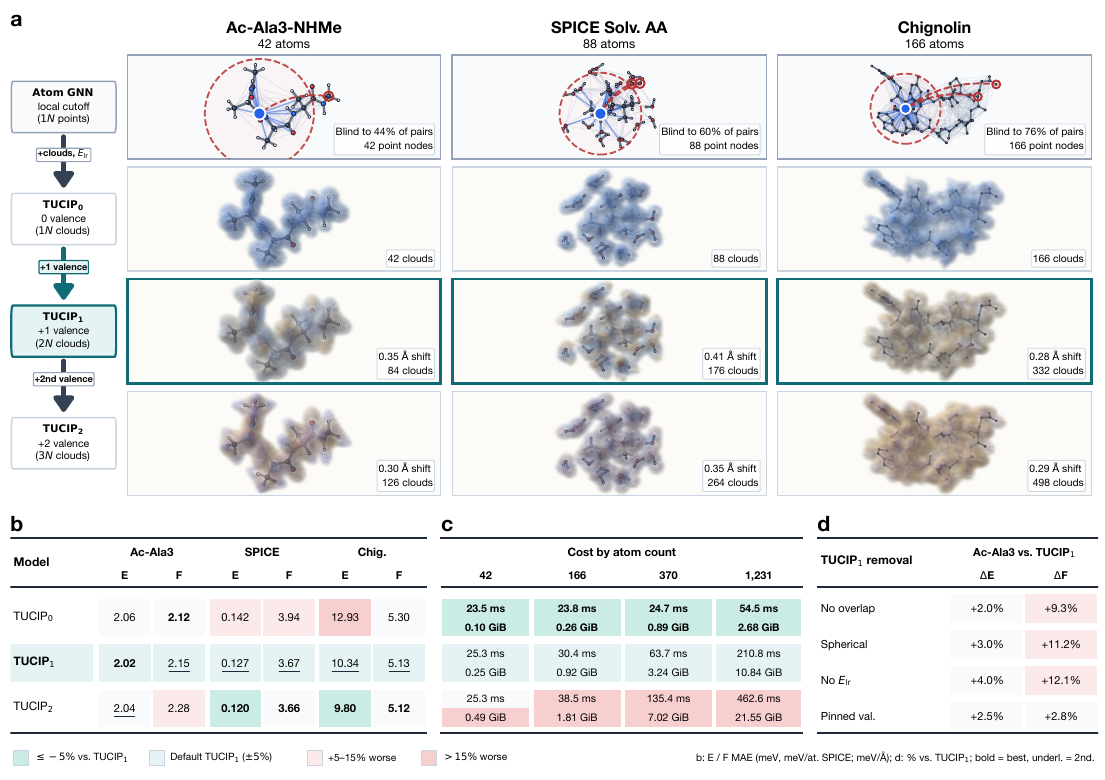}
  \caption{\textbf{Learned Gaussian clouds and parameter-matched ablations.} \textbf{(a)}~PCA-aligned conformations from a local point-atom graph ($r_{\max}=5.5\;\angstrom{}$; dashed circle, blue local edges, crimson beyond-cutoff links) to \methodk{0}, default \methodk{1} (teal frame), and \methodk{2} (blue nuclear, amber/violet valence clouds; covariances rescaled per panel). \textbf{(b)}~Energy and force MAE on Ac-Ala3-NHMe, Chignolin, and SPICE-MACE-OFF (16-epoch Macro-7). \textbf{(c)}~Conservative $E+\mathbf{F}$ latency and peak VRAM on one RTX~5090. \textbf{(d)}~Single-ingredient removal on Ac-Ala3-NHMe vs.\ \methodk{1}.}
  \label{fig:ablation}
\end{figure}

\subsection{Which Ingredients Matter?}
\label{sec:mechanistic}

At matched parameter count (\cref{fig:ablation}a--d), we first isolate how ellipsoidal shape, overlap, and mobile valence clouds affect accuracy and cost. Even at $r_{\max}=5.5\;\angstrom{}$, an atom graph omits $44\%$, $60\%$, and $76\%$ of atom pairs on Ac-Ala3-NHMe, SPICE Solv.~AA, and Chignolin (\cref{fig:ablation}a, top). Replacing points with anisotropic clouds and $E_{\mathrm{lr}}$ addresses both limits (\cref{fig:ablation}d): on Ac-Ala3-NHMe, collapsing \methodk{1} ellipsoids to spheres raises force MAE by $11\%$, removing overlap raises it by $9\%$, and ablating $E_{\mathrm{lr}}$ raises force MAE by $12\%$ and energy MAE by $4\%$. By comparison, removing the four-body triple product or the eight-shell edge basis raises force MAE by $1.9\%$ and $8.4\%$, respectively.

Sweeping valence cloud count $k \in \{0, 1, 2\}$ across regimes shows when off-nuclear mobility matters most (\cref{fig:ablation}b). On Ac-Ala3-NHMe, \methodk{1} attains the lowest energy MAE, matches \methodk{0} on forces, and beats pinning the valence cloud on the nucleus. As polarity and elemental diversity grow, off-nuclear capacity pays off sharply: Chignolin energy MAE drops by $20\%$ from \methodk{0} to \methodk{1} and another $5\%$ for \methodk{2}, with SPICE-MACE-OFF Macro-7 following the same trend. Moving from \methodk{1} to \methodk{2}, however, leaves Chignolin and SPICE force MAE flat while roughly doubling latency and memory on large structures (\cref{fig:ablation}c). At $32$ SPICE epochs and $\sim 5$M parameters, \methodk{1} also reduces zero-shot 3B-69 MAE by $32.7\%$ relative to \methodk{0}. In practice, \methodk{1} serves as the default operating point for accuracy and transfer, while \methodk{0} targets high-throughput thousand-atom evaluation.

\Needspace{10\baselineskip}
\subsection{MD22: Molecules Larger Than the Cutoff}

\begin{table}[!htbp]
  \caption{MD22 held-out energy (meV) / force (meV/\angstrom{}) MAE (atom counts in parentheses). \methodk{1} trains for $\sim 190\;\text{k}$ updates ($285\;\text{k}$ on Ac-Ala3-NHMe; $100\text{--}1{,}338$ epochs) vs.\ $3{,}000$ epochs for GotenNet-B \citep{aykent2025gotennet}. Other baselines follow \citet{chmiela2023md22} and \citet{kovacs2023maceeval}; Params lists counts from \citet{li2024lsrm} (dashes unreported). Bold and underlining mark the best and second-best values.}
  \label{tab:md22}
  \centering
    \begin{small}
      \setlength{\tabcolsep}{2.8pt}
      \resizebox{\textwidth}{!}{%
      \begin{tabular}{@{}lrccccccc@{}}
        \toprule
        Model & Params & \shortstack{Ac-Ala3-\\NHMe\\(42)} & \shortstack{DHA\\(56)} & \shortstack{AT-AT\\(60)} & \shortstack{Stachyose\\(87)} & \shortstack{AT-AT-\\CG-CG\\(118)} & \shortstack{Buckyball-\\catcher\\(148)} & \shortstack{Nanotube\\(370)} \\
        \midrule
        sGDML & Kernel & 16.92/34.55 & 56.88/32.41 & 31.37/29.97 & 175.61/29.24 & 60.21/30.48 & 50.74/29.49 & 173.99/22.68 \\
        TorchMD-Net & 3.5M & 4.86/8.15 & 5.23/5.24 & 4.86/8.83 & 6.04/8.33 & 8.99/14.13 & 22.50/14.39 & 63.88/43.50 \\
        Allegro & 15.1M & 4.42/4.63 & 5.00/3.17 & 6.19/4.13 & 10.78/4.21 & 17.06/5.55 & 22.80/3.85 & 95.82/14.87 \\
        MACE & 4.2M & 2.69/3.80 & 5.68/2.80 & 4.73/4.30 & 5.38/3.80 & 6.85/5.00 & 20.86/3.70 & 71.77/12.00 \\
        Equiformer & 3.0M & 3.59/3.49 & 7.75/2.19 & 5.68/4.16 & 6.09/2.75 & 6.55/5.43 & 17.25/4.83 & 51.80/11.91 \\
        ViSNet & 2.2M & 3.45/4.21 & 6.62/2.90 & 7.32/4.64 & 5.56/3.77 & 8.65/6.78 & 19.17/5.79 & 44.83/17.17 \\
        QuinNet & -- & 3.64/2.95 & 5.20/2.23 & 6.07/2.98 & 9.97/2.35 & 16.48/5.52 & 24.39/4.73 & 78.62/10.72 \\
        SO3krates & -- & 14.61/10.58 & 16.43/10.49 & 7.72/9.37 & 19.17/18.86 & 14.96/14.40 & 16.52/10.28 & 43.06/31.53 \\
        Equiformer-LSRM & -- & 3.38/3.85 & 3.81/2.32 & 4.37/3.82 & 5.43/2.74 & 5.79/4.62 & -- & -- \\
        ViSNet-LSRM & 1.7M & 2.84/3.91 & 3.79/2.59 & 3.35/3.39 & 4.57/3.33 & 4.92/4.61 & 18.30/4.45 & 79.05/14.70 \\
        GotenNet-B & $\ge$11.5M & \underline{2.19}/\underline{2.46} & \textbf{2.49}/\textbf{1.83} & \underline{2.36}/\underline{2.07} & \textbf{2.92}/\textbf{1.85} & \underline{4.00}/\underline{3.23} & \underline{13.15}/\underline{3.42} & \underline{28.80}/\underline{8.19} \\
        \midrule
        \textbf{\methodk{1}} & 5.0M & \textbf{2.02}/\textbf{2.15} & \underline{2.71}/\underline{1.85} & \textbf{1.95}/\textbf{1.96} & \underline{2.95}/\underline{2.15} & \textbf{2.87}/\textbf{2.16} & \textbf{10.61}/\textbf{2.55} & \textbf{23.88}/\textbf{8.04} \\
        \bottomrule
      \end{tabular}}
    \end{small}
\end{table}

The seven MD22 systems \citep{chmiela2023md22} span supramolecular host--guest complexes and biopolymers well beyond the $5.5\;\angstrom{}$ cutoff, testing whether one potential resolves stiff covalent bonding alongside long-range dispersion and stacking (\cref{tab:md22}). With fewer than half the parameters of GotenNet-B, \methodk{1} ranks first in $10$ of $14$ energy and force comparisons. It cuts force MAE by $33\%$ on AT-AT-CG-CG and $25\%$ on buckyball-catcher. It ranks second on both metrics for DHA and stachyose after $100$ epochs versus GotenNet-B's $3{,}000$.

\FloatBarrier
\subsection{Chignolin Without Fragmentation}

\begin{figure}[!htb]
  \centering
  \includegraphics[width=0.55\linewidth]{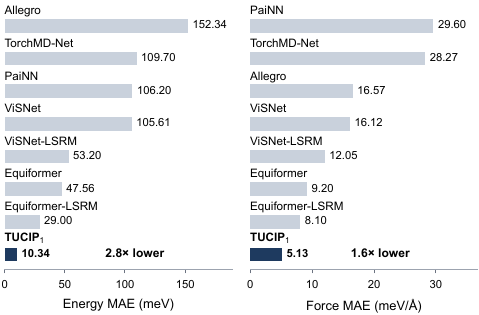}
  \caption{\textbf{Lower energy and force errors on unfragmented Chignolin.} Held-out test MAE under the $7{:}1{:}2$ split and baselines from \citet{li2024lsrm} (converted from kcal/mol and kcal/mol/\angstrom{}). The ratios compare \methodk{1} against Equiformer-LSRM.}
  \label{fig:chignolin}
\end{figure}

The Chignolin benchmark covers folded and unfolded conformations of a 166-atom protein with long-range backbone hydrogen bonds that prior nonlocal models addressed by fragmenting the chain. Across $1{,}909$ held-out conformations, \methodk{1} reduces energy MAE by $64\%$ and force MAE by $37\%$ relative to Equiformer-LSRM without fragmenting the protein (\cref{fig:chignolin}). Across the folded-to-unfolded map defined by two backbone hydrogen-bond distances, the mean force error in $61$ of $62$ populated bins falls below Equiformer-LSRM's overall test mean.

\FloatBarrier
\subsection{QM7-X: Molecules Never Seen in Training}

\begin{table}[!htbp]
  \caption{QM7-X held-out energy (meV) and force (meV/\angstrom{}) MAE on known molecules and 25 unseen graphs ($10{,}100$ frames per panel). \methodk{1} uses $100$k frames ($20$ epochs, seed $0$) or $3.6$M frames ($8$ epochs, three-seed mean). Protocol and baselines follow \citet{unke2021spookynet} and \citet{frank2022so3krates}. Bold and underlining mark the best and second-best values.}
  \label{tab:qm7x}
  \centering
    \begin{normalsize}
      \renewcommand{\arraystretch}{1.3}
      \begin{tabular*}{\linewidth}{@{\extracolsep{\fill}}llrrrr@{}}
        \toprule
        & & \multicolumn{2}{c}{Known molecules} & \multicolumn{2}{c}{Unseen molecules} \\
        \cmidrule(lr){3-4}\cmidrule(lr){5-6}
        Model & Labels & E & F & E & F \\
        \midrule
        SchNet & $E + F$ & 50.85 & 53.70 & 51.28 & 62.77 \\
        PaiNN & $E + F$ & 15.69 & 20.30 & 17.59 & 24.16 \\
        SO3krates ($F=132$) & $E + F$ & 16.82 & 20.42 & 21.73 & 25.21 \\
        SO3krates ($F=264$) & $E + F$ & 15.23 & 18.45 & 21.75 & 23.17 \\
        SO3krates + non-local & $E + F$ & 16.18 & 19.88 & 20.07 & 24.24 \\
        SpookyNet & $E + F + D$ & \underline{10.62} & 14.85 & \underline{13.15} & 17.33 \\
        \midrule
        \textbf{\methodk{1} (100k)} & $E + F$ & 10.86 & \underline{10.81} & 16.13 & \underline{13.50} \\
        \textbf{\methodk{1} (3.6M)} & $E + F$ & \textbf{3.40} & \textbf{3.40} & \textbf{3.91} & \textbf{4.38} \\
        \bottomrule
      \end{tabular*}
    \end{normalsize}
\end{table}

QM7-X \citep{hoja2021qm7x} tests generalization across chemical composition and off-equilibrium geometries to molecular graphs withheld from training. Using $100{,}000$ frames ($2.8\%$ of the full set), \methodk{1} achieves lower force MAE than all six baselines on both test panels (\cref{tab:qm7x}). Using only energy and force labels, it cuts force MAE relative to dipole-supervised SpookyNet \citep{unke2021spookynet} by $27\%$ on known molecules and $22\%$ on unseen molecules. With $3.6$ million frames, \methodk{1} leads all four comparisons, reducing energy and force MAE on the $25$ unseen graphs by $70\%$ and $75\%$, respectively, relative to SpookyNet.

\textbf{What do mobile centers encode?} To test whether off-nuclear positions learned solely from energies and forces encode transferable molecular dipoles, we froze each full-data QM7-X potential and fitted $16$ scalar weights to reference dipoles on $100{,}000$ training frames. On unseen molecules, retaining the learned cloud positions improved dipole prediction in all three seeds. Mean dipole error fell by $15.5\%$ relative to placing the same charges on the nuclei and by $31.8\%$ relative to a readout of the top $16$ backbone vector modes.

\Needspace{16\baselineskip}
\subsection{SPICE-MACE-OFF: Ten Elements and Intermolecular Interactions}

\begin{table}[!htbp]
  \caption{SPICE-MACE-OFF held-out energy (E, meV/atom) and force (F, meV/\angstrom{}) MAE across the seven test subsets ($50{,}195$ frames; baselines from \citep{kovacs2025maceoff,kim2025maceles,fu2025esen}). Macro-7 averages subsets equally. Weighted uses frame counts for energy and force-component counts for forces. For DPA4-Air we recompute both aggregates from the seven subset MAEs (rounded to two decimals) in place of the geometric mean reported by \citet{li2026dpa4}. EScAIP-45M$^\dagger$ uses direct forces; all other models are conservative. Bold and underlining mark the best and second-best values.}
  \label{tab:spice}
  \centering
    \begin{small}
      \setlength{\tabcolsep}{2.8pt}
      \resizebox{\textwidth}{!}{%
      \begin{tabular}{@{}lrrl*{9}{r}@{}}
        \toprule
        Model & Params & Budget & & PubChem & DES Mon. & DES Dim. & Dipept. & Solv. AA & Water & QMugs & Macro-7 & Weighted \\
        \midrule
        \multirow{2}{*}{MACE-OFF23(S)} & \multirow{2}{*}{0.7M} & \multirow{2}{*}{190 ep} & E & 1.41 & 1.04 & 0.98 & 0.84 & 1.60 & 1.67 & 1.03 & 1.224 & 1.272 \\
         &  &  & F & 35.68 & 17.63 & 16.31 & 25.07 & 38.56 & 28.53 & 41.45 & 29.03 & 32.43 \\
        \addlinespace[3pt]
        \multirow{2}{*}{MACE-OFF23(M)} & \multirow{2}{*}{1.4M} & \multirow{2}{*}{190 ep} & E & 0.91 & 0.63 & 0.58 & 0.52 & 1.21 & 0.76 & 0.69 & 0.757 & 0.805 \\
         &  &  & F & 20.57 & 9.36 & 9.02 & 14.27 & 23.26 & 15.27 & 23.58 & 16.48 & 18.63 \\
        \addlinespace[3pt]
        \multirow{2}{*}{MACE-OFF23(L)} & \multirow{2}{*}{4.7M} & \multirow{2}{*}{190 ep} & E & 0.88 & 0.59 & 0.54 & 0.42 & 0.98 & 0.83 & 0.45 & 0.670 & 0.770 \\
         &  &  & F & 14.75 & 6.58 & 6.62 & 10.19 & 19.43 & 13.57 & 16.93 & 12.58 & 13.39 \\
        \addlinespace[3pt]
        \multirow{2}{*}{MACELES-OFF} & \multirow{2}{*}{1.9M} & \multirow{2}{*}{--} & E & 0.71 & 0.54 & 0.47 & 0.52 & 0.82 & 0.69 & 0.76 & 0.644 & 0.637 \\
         &  &  & F & 17.24 & 7.65 & 7.48 & 11.46 & 18.37 & 12.54 & 20.11 & 13.55 & 15.58 \\
        \addlinespace[3pt]
        \multirow{2}{*}{EScAIP-45M$^\dagger$} & \multirow{2}{*}{45M} & \multirow{2}{*}{--} & E & 0.53 & 0.41 & 0.38 & 0.31 & 0.61 & 0.72 & 0.41 & 0.481 & 0.482 \\
         &  &  & F & 5.86 & 3.48 & 2.18 & 5.21 & 11.52 & 10.31 & 8.74 & 6.76 & 5.32 \\
        \addlinespace[3pt]
        \multirow{2}{*}{eSEN-3.2M} & \multirow{2}{*}{3.2M} & \multirow{2}{*}{100 ep} & E & 0.22 & 0.17 & 0.20 & 0.10 & 0.30 & 0.24 & 0.16 & 0.199 & 0.211 \\
         &  &  & F & 6.10 & 1.85 & 2.77 & 3.04 & 5.76 & 3.88 & 5.70 & 4.16 & 5.49 \\
        \addlinespace[3pt]
        \multirow{2}{*}{eSEN-6.5M} & \multirow{2}{*}{6.5M} & \multirow{2}{*}{100 ep} & E & 0.15 & \underline{0.13} & 0.15 & \underline{0.07} & 0.25 & \underline{0.15} & 0.12 & 0.146 & 0.148 \\
         &  &  & F & \underline{4.21} & \underline{1.24} & 2.12 & \underline{2.00} & 3.68 & 2.50 & \underline{3.78} & \underline{2.79} & \underline{3.81} \\
        \addlinespace[3pt]
        \multirow{2}{*}{DPA4-Air} & \multirow{2}{*}{5.1M} & \multirow{2}{*}{2M st.} & E & \textbf{0.13} & 0.17 & \underline{0.11} & \textbf{0.06} & \underline{0.13} & 0.16 & \textbf{0.07} & \underline{0.119} & \underline{0.124} \\
         &  &  & F & \textbf{3.59} & \textbf{1.22} & \textbf{1.23} & \textbf{1.68} & \underline{3.59} & \underline{2.47} & \textbf{2.91} & \textbf{2.38} & \textbf{3.17} \\
        \midrule
        \multirow{2}{*}{\textbf{\methodk{1}}} & \multirow{2}{*}{5.0M} & \multirow{2}{*}{64 ep} & E & \underline{0.14} & \textbf{0.08} & \textbf{0.08} & \textbf{0.06} & \textbf{0.08} & \textbf{0.07} & \underline{0.09} & \textbf{0.086} & \textbf{0.120} \\
         &  &  & F & 4.81 & 1.62 & \underline{1.46} & 2.41 & \textbf{2.95} & \textbf{1.90} & 4.36 & \underline{2.79} & 4.21 \\
        \bottomrule
      \end{tabular}}
    \end{small}
\end{table}

SPICE-MACE-OFF \citep{eastman2023spice,donchev2021des370k,isert2022qmugs} tests one potential across ten elements and seven chemical subsets. By epoch $32$, \methodk{1} beats DPA4-Air on Macro-7 energy MAE ($0.105$ vs.\ $0.119\;\text{meV/atom}$, \cref{tab:si_ablation_numeric,tab:spice}). The final model reduces this error by $27.4\%$ relative to DPA4-Air, $41\%$ relative to eSEN-6.5M, and $87\%$ relative to MACELES-OFF. Averaging the seven reported subset errors equally, \methodk{1} also beats DPA4-Plus \citep{li2026dpa4} on energy ($0.086$ vs.\ $0.091\;\text{meV/atom}$) with $43\%$ fewer parameters. \methodk{1} leads DPA4-Air on frame-weighted energy and matches eSEN-6.5M on Macro-7 force MAE.

\begin{figure}[!htb]
  \centering
  \includegraphics[width=\textwidth]{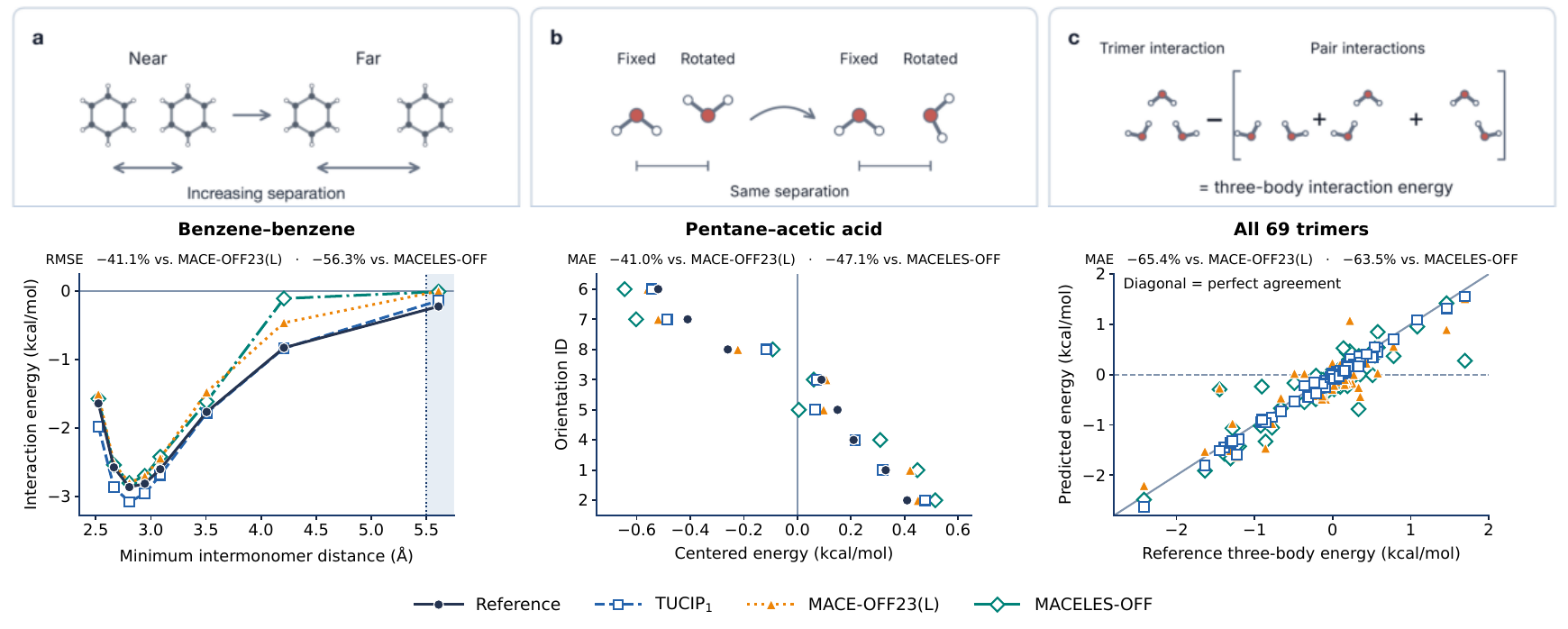}
  \caption{\textbf{Frozen \methodk{1} captures radial, angular, and non-additive intermolecular interactions.} Top schematics illustrate each geometric operation; bottom panels compare frozen SPICE-trained checkpoints. Percentages summarize each full benchmark. \methodk{1} beats both baselines on $52/66$ curves by RMSE, $50/66$ scans by centered MAE and $20/23$ crystals by MAE. \textbf{(a)}~S66x8 dissociation (median \methodk{1} RMSE among complexes reaching past the shaded $5.5\;\angstrom{}$ cutoff). \textbf{(b)}~S66a8 fixed-separation rotation (lower median by centered MAE, centered and sorted by reference energy). \textbf{(c)}~3B-69 non-additive three-body energies at unchanged geometries.}
  \label{fig:transfer_physics}
\end{figure}

\subsection{Transfer to Intermolecular Interaction Energies}
\label{sec:transfer}

We compare the frozen SPICE-trained \methodk{1} checkpoint with official MACE-OFF23(L) \citep{kovacs2025maceoff} and LES-augmented MACELES-OFF \citep{kim2025maceles} weights on identical unrelaxed geometries and double-precision energy subtractions.

\Needspace{9\baselineskip}
\textbf{Radial separation.} S66x8 probes how accurately a potential follows a dimer from close contact to dissociation. Across all $528$ BEGDB geometries \citep{rezac2011s66}, \methodk{1} achieves $0.210\;\text{kcal/mol}$ RMSE, $41.1\%$ below MACE-OFF23(L) ($0.357$) and $56.3\%$ below MACELES-OFF ($0.481$, \cref{fig:transfer_physics}a). It also outperforms FeNNix-Bio1(M) ($0.292$, \citep{ple2025fennix}). On the $19$ geometries whose closest interfragment nuclei are more than $5.5\;\angstrom{}$ apart, \methodk{1} reaches $0.071\;\text{kcal/mol}$ MAE versus $0.208$ for MACE-OFF23(L) and $0.189$ for MACELES-OFF.

\textbf{Relative orientation.} Rotating one molecule relative to another at fixed separation holds intermolecular distance nearly constant, isolating directional electrostatics (such as hydrogen-bond alignment and dipole--quadrupole coupling) that isotropic or purely radial models struggle to resolve. On the $528$ complex-centered S66a8 orientations \citep{rezac2011s66x8}, \methodk{1} MAE is $0.057\;\text{kcal/mol}$ versus $0.097$ for MACE-OFF23(L) ($-41.0\%$) and $0.109$ for MACELES-OFF ($-47.1\%$; \cref{fig:transfer_physics}b), ordering $96.0\%$ of pairs correctly (versus $94.1\%$ and $92.7\%$).

\textbf{Non-additive three-body interactions.} Pairwise energies alone cannot capture how two neighbors jointly polarize a molecule. On 3B-69 \citep{rezac20153b69}, $\Delta E_{3\mathrm{B}}=E_{ABC}-E_{AB}-E_{AC}-E_{BC}+E_A+E_B+E_C$ across $69$ crystal trimers gives $0.079\;\text{kcal/mol}$ MAE, $65.4\%$ below MACE-OFF23(L) ($0.228$; \cref{fig:transfer_physics}c) and $63.5\%$ below MACELES-OFF ($0.216$). Averaged over the three trimers in each crystal, \methodk{1} achieves lower MAE than MACE-OFF23(L) on all $23$ crystals. After separating the three monomers by rigid translations of $100\;\angstrom{}$, the mean absolute three-body energy across all $69$ trimers is $0.00036\;\text{kcal/mol}$.

\Needspace{11\baselineskip}
\subsection{Conservative Dynamics}

We tested energy conservation with $10$ ps microcanonical rollouts on buckyball-catcher and Chignolin. All $18$ trajectories remained finite across three seeds and $k\in\{0,1,2\}$. For \methodk{1}, mean absolute energy drift was $0.00041$ and $0.00256\;\text{meV/atom/ps}$, respectively.

To test long-timescale stability and structural fidelity at elevated temperature, all $15$ Ac-Ala3-NHMe trajectories remained intact for $300$ ps at $500$ K under the $0.5\;\angstrom{}$ bond-deviation criterion. After equilibration, the pooled pair-distance distribution differed from the MD22 reference by $0.0589$ in integrated absolute error, just $0.0061$ above the discrepancy between the two reference halves.

\Needspace{10\baselineskip}
\subsection{Scaling with System Size and Compute Cost}
\label{sec:pareto}

\begin{figure}[!htb]
  \centering
  \includegraphics[width=\textwidth]{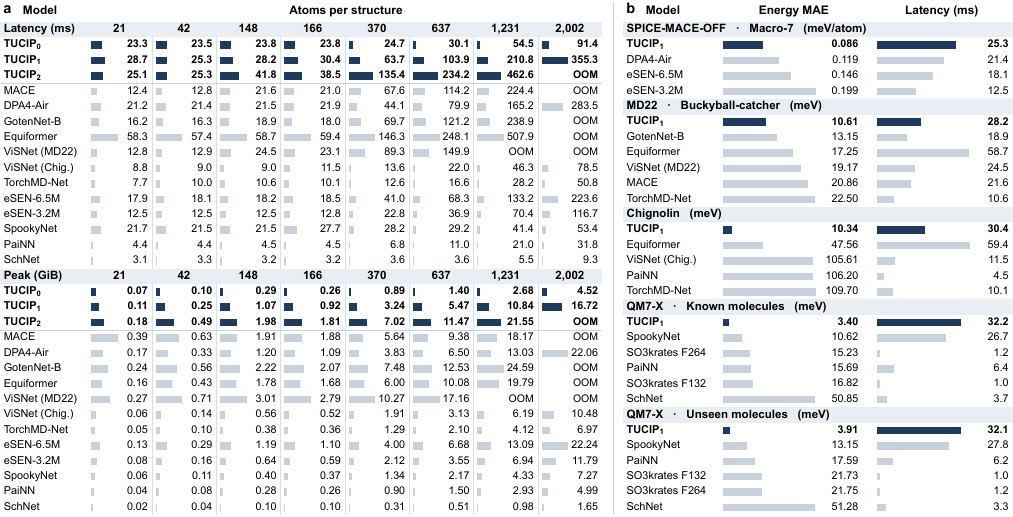}
  \caption{\textbf{Single-structure energy and force evaluation on one RTX~5090.} \textbf{(a)} Each atom count has separate bar scales for latency and peak memory. OOM denotes out of memory. \textbf{(b)} Selected models ranked by test energy MAE. Bars scale within each benchmark. SPICE timings use Ac-Ala3-NHMe and the OMol25 checkpoint for DPA4-Air.}
  \label{fig:scaling_cost}
\end{figure}

On the double-walled nanotube, crambin, and ubiquitin, \methodk{1} outperforms MACE in both latency and peak memory in all six rounds (\cref{fig:scaling_cost}a). Median latency falls by $5.8\%$, $9.0\%$, and $6.1\%$, respectively, and peak memory by $40$--$42\%$. On ubiquitin, \methodk{0} takes $54.5$ ms and $2.68$~GiB. Both variants fit on one GPU for solvated Chignolin ($2{,}002$ atoms), where MACE runs out of memory.

\methodk{1} achieves the lowest energy MAE in all five groups in \cref{fig:scaling_cost}b. On Chignolin, it reduces energy MAE by $78\%$ and latency by $49\%$ relative to Equiformer. Across all six systems tested in batches, \methodk{1} delivers $1.10$--$1.34\times$ the throughput of MACE, while \methodk{0} reaches $4.25\times$ on crambin.

We reuse each cloud's projections across edges and tile both the gradient computation and the all-pairs sum to limit memory use. In a separate ablation on ubiquitin, long-range interactions add $1.6$ ms ($0.7\%$) with no measurable increase in peak memory.

\Needspace{15\baselineskip}
\section{Conclusion and Limitations}
\label{sec:conclusion}

We introduced \method{}, an exact $O(3)$-equivariant potential that learns directional bonding and long-range interactions from energies and forces alone. Anisotropic overlap captures orientation at fixed separation, while mobile valence clouds encode transferable dipoles and improve three-body energies, with $k$ tuning conservative evaluation cost.

The benefits of mobile centers vary across chemical environments, motivating an element-dependent cloud count. Whole-graph neutralization can leave residual fragment charges and energy offsets at dissociation; hardness-weighted projection or cloud charge equilibration could address these offsets and extend the model to charged systems, while particle mesh Ewald and virial stress would support periodic simulations at constant pressure. Together, unifying local overlap and global interactions in one tunable cloud primitive offers a versatile foundation for molecular and biomolecular simulation.

\begin{availability}
We use MD22, Chignolin, \href{https://doi.org/10.5281/zenodo.4288677}{QM7-X v2.0}, and \href{https://doi.org/10.17863/CAM.107498}{SPICE-MACE-OFF}. The self-contained \method{} implementation, custom sparse-graph Triton autograd kernels, deterministic split manifests, and evaluation scripts are publicly available at \url{https://github.com/KurbanIntelligenceLab/TUCIP}.
\end{availability}

\begin{acknowledgments}
The authors thank Texas A\&M University for computing resources supporting this research.
\end{acknowledgments}

\begin{aidisclosure}
The authors used Google Gemini 4 Carbon and Neon to assist with literature searches, software development, experiment execution, and mathematical derivations. OpenAI GPT-6.3 Astra assisted with manuscript revisions, figure preparation, numerical comparisons, proof checks, and planning the organization of the code repository. Verification included recomputing metrics from saved predictions, comparing equations with the implementation, and checking selected identities in Lean~4. The authors directed the work and take responsibility for the manuscript and results.
\end{aidisclosure}

\begin{impactstatement}
This paper introduces an equivariant representation and conservative neural potential for atomistic molecular simulation. Accurate and energy-conserving interatomic potentials can reduce the computational cost of quantum-chemical screening across biomolecular modeling, supramolecular chemistry, and drug-like chemical space. As with general-purpose atomistic simulation methods, any downstream deployment in molecular design should incorporate standard experimental validation and chemical safety oversight; we identify no additional ethical risks beyond those shared across computational chemistry and machine learning.
\end{impactstatement}

\clearpage
\pdfbookmark[1]{References}{references}
\begingroup
\renewcommand{\bibfont}{\footnotesize}
\raggedright
\bibliography{references}
\endgroup

\clearpage
\appendix
\counterwithin{table}{section}
\counterwithin{figure}{section}
\interdisplaylinepenalty=10000
\counterwithin{equation}{section}
\renewcommand{\theHequation}{appendix.\thesection.\arabic{equation}}
\section{Architecture Equations and Exact \texorpdfstring{$O(3)$}{O(3)} Equivariance Proof}
\label{app:arch_proof}

\paragraph{Cloud initialization and neighbor list}
A $32$-channel exponential-sinc basis with bounded curvature ($r_0=0.06\;\angstrom{}$, $C^3$ cutoff) initializes the shifts and $196$ scalar, $72$ polar-vector, and $32$ symmetric traceless quadrupole channels. The gate in \cref{eq:radial_squash} uses $\varepsilon_{\mathrm{rad}}=10^{-6}$ and a seventh-order Taylor expansion near zero. It bounds both the initial shift and each displacement from $\boldsymbol{\mu}_m^{(0)}$ by $\Delta\mu_{\max}=0.50\;\angstrom{}$, keeping each center within $1.00\;\angstrom{}$ of its nucleus. Any pair within $5.5\;\angstrom{}$ therefore started at most $6.50\;\angstrom{}$ apart. We build the sparse graph once from $\boldsymbol{\mu}^{(0)}$ with Verlet radius $r_{\mathrm{list}}=r_{\max}+2\Delta\mu_{\max}+0.05\;\angstrom{}=6.55\;\angstrom{}$.

In \cref{eq:spd_cov}, $s_{\mathrm{iso},m}=s_{\min}+\operatorname{softplus}(\tilde{s}_m)$ with $s_{\min}=0.20\;\angstrom{}$ and a soft ceiling knee at $3.70\;\angstrom{}$ in full-data QM7-X and SPICE-MACE-OFF. We rescale each projection $\mathbf{X}$ by $(1+\sqrt{\|\mathbf{X}\|_F^2+10^{-6}})^{-1}$ to obtain $\tilde{\mathbf{v}}$ and $\tilde{\mathbf{Q}}$. Scalar gates enforce $\gamma_{\mathrm{v},m,c}\geq0$ via $\operatorname{softplus}$ and $|\gamma_{\mathrm{q},m,c}|\leq0.12/\sqrt{32}$ via $\tanh$.

\paragraph{Interaction blocks and core repulsion}
Let $\psi_{C^3}(x) = 1 - 35x^4 + 84x^5 - 70x^6 + 20x^7$ on $x \in [0, 1)$ ($\psi_{C^3}(x) = 0$ for $x \ge 1$) denote the $C^3$-smooth cutoff polynomial, $d_{\mathrm{soft},mn} = \sqrt{\|\mathbf{d}_{mn}\|_2^2 + r_{0,mn}^2}$, $d_{\mathrm{eff},mn} = d_{\mathrm{soft},mn} - r_{0,mn}$ (with $r_{0,mn} = r_{0,\mathrm{intra}} = 0.25\;\angstrom{}$ for intra-atomic pairs and $r_0 = 0.06\;\angstrom{}$ otherwise), $\tilde{\mathbf{u}}_{mn} = \mathbf{d}_{mn}/d_{\mathrm{soft},mn}$, and $\mathbf{T}_2(\tilde{\mathbf{u}}_{mn}) = \tilde{\mathbf{u}}_{mn}\tilde{\mathbf{u}}_{mn}^\top - \frac{1}{3}\|\tilde{\mathbf{u}}_{mn}\|_2^2\mathbf{I}_3$. Each interaction block $\ell$ forms the following invariants and equivariant updates from normalized node states $(\hat{\mathbf{h}}_m, \hat{\mathbf{V}}_m, \hat{\mathbf{Q}}_m)$ and persistent edge states $(\mathbf{w}_{mn}, \mathbf{B}_{mn})$:
\begin{enumerate}
  \item \textbf{Three-body, transverse, and four-body invariants.} Bias-free linear projections of $\hat{\mathbf{V}}_m, \hat{\mathbf{Q}}_m$ produce multi-channel directional streams $(\mathbf{v}_m, \mathbf{v}_m^{(\mathrm{t})}, \mathbf{v}_m^{(d)}, \mathbf{q}_m^{(f)}, \dots)$. Three-body features include signed longitudinal cosines $\mathbf{v}_m \cdot \tilde{\mathbf{u}}_{mn}$ and $\mathbf{v}_n \cdot \tilde{\mathbf{u}}_{mn}$, transverse vector products $(\mathbf{v}_m \cdot \mathbf{v}_n)\|\tilde{\mathbf{u}}_{mn}\|_2^2 - (\mathbf{v}_m \cdot \tilde{\mathbf{u}}_{mn})(\mathbf{v}_n \cdot \tilde{\mathbf{u}}_{mn})$, quadrupole projections $\tilde{\mathbf{u}}_{mn}^\top \mathbf{Q}_m \tilde{\mathbf{u}}_{mn}$ and transverse contractions $(\mathbf{Q}_m\tilde{\mathbf{u}}_{mn})\cdot(\mathbf{Q}_n\tilde{\mathbf{u}}_{mn})\|\tilde{\mathbf{u}}_{mn}\|_2^2 - (\tilde{\mathbf{u}}_{mn}^\top\mathbf{Q}_m\tilde{\mathbf{u}}_{mn})(\tilde{\mathbf{u}}_{mn}^\top\mathbf{Q}_n\tilde{\mathbf{u}}_{mn})$. We also form $16$ parity-even ($0^+$) coupled pairs of four-body scalar triple products:
  \begin{equation}
    s_{\mathrm{even},mn,c} = \big((\mathbf{v}_{m,2c-1}^{(\mathrm{t})} \times \mathbf{v}_{n,2c-1}^{(\mathrm{t})}) \cdot \tilde{\mathbf{u}}_{mn}\big)\big((\mathbf{v}_{m,2c}^{(\mathrm{t})} \times \mathbf{v}_{n,2c}^{(\mathrm{t})}) \cdot \tilde{\mathbf{u}}_{mn}\big), \qquad c = 1,\dots,16.
  \end{equation}
  \item \textbf{$8$-shell multi-scale anisotropic radial-angular edge basis ($\ell = 0,1,2$).} We initialize eight trainable widths $\tau_s$ on a logarithmic grid from $0.35$ to $5.5\;\angstrom{}$. With $\sigma_{\parallel,mn,s}^2 = \tilde{\mathbf{u}}_{mn}^\top\boldsymbol{\Sigma}_{mn}\tilde{\mathbf{u}}_{mn} + \tau_s^2$, $\sigma_{\mathrm{iso},mn,s}^2 = \frac{1}{3}\operatorname{tr}(\boldsymbol{\Sigma}_{mn}) + \tau_s^2$, $p_{m,s} = (\mathbf{v}_{m,s}^{(d)}\cdot\tilde{\mathbf{u}}_{mn})d_{\mathrm{soft},mn}/\sigma_{\parallel,mn,s}^2$, and $q_{m,s} = \langle \mathbf{Q}_{m,s}^{(f)}, \mathbf{T}_2(\tilde{\mathbf{u}}_{mn}) \rangle_F$, the radial-angular edge features are
  \begin{align}
    I^{(0)}_{mn,s} &= \exp\!\left(-\frac{\|\mathbf{d}_{mn}\|_2^2}{2\sigma_{\parallel,mn,s}^2}\right)\sigma_{\parallel,mn,s}^{-1}\,\sigma_{\mathrm{iso},mn,s}^{-2}, \\
    I^{(1)}_{mn,s} &= I^{(0)}_{mn,s}\!\left(\frac{\mathbf{v}_{m,s}^{(d)}\cdot\mathbf{v}_{n,s}^{(d)}}{\sigma_{\mathrm{iso},mn,s}^2} - p_{m,s}p_{n,s}\right), \qquad
    I^{(2)}_{mn,s} = I^{(0)}_{mn,s}\!\left(\frac{q_{m,s} + q_{n,s}}{2} + q_{m,s}q_{n,s}\right).
  \end{align}
  \item \textbf{Cartesian cross-attention.} With $H=4$ heads, head decay $\lambda_h = \operatorname{softplus}(\tilde{\lambda}_h)$, and edge-geometry plus persistent-state bias $g_{mn,h}$, attention weights use bounded logits $\ell_{mn,h}$, cutoff envelope $\psi_{C^3}(x_{mn})$ (with $x_{mn} = d_{\mathrm{eff},mn}^{\mathrm{cut}}/d_{\mathrm{eff},\max}$, where $d_{\mathrm{eff},mn}^{\mathrm{cut}} = \sqrt{\|\mathbf{d}_{mn}\|_2^2 + r_0^2} - r_0$ and $d_{\mathrm{eff},\max} = \sqrt{r_{\max}^2 + r_0^2} - r_0$ use fixed $r_0 = 0.06\;\angstrom{}$ so support ends strictly at physical $d = r_{\max} = 5.5\;\angstrom{}$, while $r_{0,\mathrm{intra}} = 0.25\;\angstrom{}$ applies to unit directions $\tilde{\mathbf{u}}_{mn}$ and attention distance decay $-\lambda_h d_{\mathrm{eff},mn}$), and self-anchor logit $b_{m,h}$:
  \begin{align}
    \ell_{mn,h} &= 8\tanh\!\left(\frac{\mathbf{q}_{m,h}\cdot\mathbf{k}_{n,h}/\sqrt{d_h} + g_{mn,h}}{8}\right) - \lambda_h d_{\mathrm{eff},mn}, \\
    \alpha_{mn,h} &= \frac{\psi_{C^3}(x_{mn})\exp(\ell_{mn,h})}{\exp(4\tanh(b_{m,h}/4)) + \sum_{n'\in\mathcal{N}(m)}\psi_{C^3}(x_{mn'})\exp(\ell_{mn',h})}.
  \end{align}
  Attention-weighted SwiGLU filter heads gate scalar messages ($0^+$), five-basis $1^-$ vector messages $(\tilde{\mathbf{u}}_{mn},\allowbreak \mathbf{A}(\boldsymbol{\Sigma}_{mn})\mathbf{d}_{mn},\allowbreak \hat{\mathbf{V}}_n,\allowbreak \hat{\mathbf{Q}}_n\tilde{\mathbf{u}}_{mn},\allowbreak \mathbf{B}_{mn})$, and four-basis $2^+$ symmetric traceless quadrupole messages $(\mathbf{T}_2(\tilde{\mathbf{u}}_{mn}),\allowbreak \hat{\mathbf{Q}}_n,\allowbreak \operatorname{sym\_tl}(\hat{\mathbf{V}}_n\otimes\tilde{\mathbf{u}}_{mn}),\allowbreak \operatorname{sym\_tl}(\mathbf{B}_{mn}\otimes\tilde{\mathbf{u}}_{mn}))$ before bias-free channel mixing. These Cartesian bases avoid Wigner-$3j$ and Clebsch--Gordan lookups.
  \item \textbf{Per-irrep $O(3)$-equivariant RMS normalization.} For $\mathbf{X}_m\in\mathbb{R}^{K\times C}$ ($K=1,3,9$ for $0^+,1^-,2^+$), the invariant mean square is $\mathrm{ms}=\|\mathbf{X}_m\|_F^2/(KC)$. With mixing coefficient $\rho$, each channel is scaled by $\gamma_c[(1-\rho)(\mathrm{ms}+\varepsilon)^{-1/2}+\rho]$, shared across all Cartesian components. Pure RMS normalization uses $\rho=0$. The default stabilizers are $\varepsilon_s=10^{-6}$ and $\varepsilon_{vq}=10^{-4}$.
  \item \textbf{ZBL covalent-core repulsion.} For softened nuclear distance $d_{ij} = \sqrt{\|\mathbf{R}_i - \mathbf{R}_j\|_2^2 + r_0^2} < r_{\mathrm{cut},ij} = 0.78(r_{\mathrm{cov},Z_i} + r_{\mathrm{cov},Z_j})$ and screening length $a_{ij} = 2\cdot 0.8854\cdot 0.52917721/(Z_i^{0.23} + Z_j^{0.23})$,
  \begin{equation}
    E_{\mathrm{core}} = \frac{14.399645\,c_{\mathrm{core}}}{\sigma_F}\sum_{i<j}\frac{Z_i Z_j}{d_{ij}}\Phi_{\mathrm{ZBL}}\!\left(\frac{d_{ij}}{a_{ij}}\right)\psi_{C^3}\!\left(\frac{d_{ij}}{r_{\mathrm{cut},ij}}\right),
  \end{equation}
  where $c_{\mathrm{core}} = 0.60$ and $\Phi_{\mathrm{ZBL}}(x) = 0.1818e^{-3.2x} + 0.5099e^{-0.9423x} + 0.2802e^{-0.4029x} + 0.02817e^{-0.2016x}$.
\end{enumerate}

\paragraph{Equivariance proof}
Write all 3D vectors as column vectors in $\mathbb{R}^3$, and let $(\mathbf{Q}, \mathbf{t}) \in O(3) \ltimes \mathbb{R}^3$ denote an arbitrary orthogonal transformation ($\mathbf{Q}^\top \mathbf{Q} = \mathbf{I}_3$, $\det\mathbf{Q} = \pm 1$) and global translation $\mathbf{t} \in \mathbb{R}^3$ acting on nuclear coordinates via $\mathbf{R}_i' = \mathbf{Q}\mathbf{R}_i + \mathbf{t}$.

\begin{proof}[Proof of Proposition~\ref{prop:o3}]
\emph{Step 1 (Base case $\ell = 0$: cloud initialization and symmetric matrix-root covariance).}
Relative nuclear displacements $\mathbf{R}_i - \mathbf{R}_j$ cancel $\mathbf{t}$ and transform as $\mathbf{Q}(\mathbf{R}_i - \mathbf{R}_j)$. Because radial basis functions depend solely on squared norms $\|\mathbf{R}_i - \mathbf{R}_j\|_2^2$ and non-scalar projections mix channels identically across Cartesian components without bias, initial scalar, vector, and symmetric traceless quadrupole states transform by $1$, $\mathbf{Q}$, and $\mathbf{Q}(\cdot)\mathbf{Q}^\top$, respectively. Since $\|\mathbf{Q}\mathbf{v}\|_2 = \|\mathbf{v}\|_2$, the radial norm gate in \cref{eq:radial_squash} satisfies $\phi_{\mathrm{rad}}(\mathbf{Q}\mathbf{v}; r_{\mathrm{cap}}) = \mathbf{Q}\phi_{\mathrm{rad}}(\mathbf{v}; r_{\mathrm{cap}})$, giving $\boldsymbol{\mu}_m^{(0)\prime} = \mathbf{Q}\boldsymbol{\mu}_m^{(0)} + \mathbf{t}$. In the symmetric matrix root $\mathbf{L}_m$ (\cref{eq:spd_cov}), scalar gates $s_{\mathrm{iso},m}, \gamma_{\mathrm{v},m,c}, \gamma_{\mathrm{q},m,c}$ are $0^+$ invariants, $\tilde{\mathbf{v}}_{m,c}'\tilde{\mathbf{v}}_{m,c}^{\prime\top} = \mathbf{Q}\tilde{\mathbf{v}}_{m,c}\tilde{\mathbf{v}}_{m,c}^\top\mathbf{Q}^\top$, and $\tilde{\mathbf{Q}}_{m,c}' = \mathbf{Q}\tilde{\mathbf{Q}}_{m,c}\mathbf{Q}^\top$; thus $\mathbf{L}_m^{(0)\prime} = \mathbf{Q}\mathbf{L}_m^{(0)}\mathbf{Q}^\top$ and $\boldsymbol{\Sigma}_m^{(0)\prime} = \mathbf{L}_m^{(0)\prime}\mathbf{L}_m^{(0)\prime\top} = \mathbf{Q}\boldsymbol{\Sigma}_m^{(0)}\mathbf{Q}^\top \succeq s_{\min}^2\mathbf{I}_3$ when $\gamma_{\mathrm{q}} = 0$ and $\succeq \mathbf{0}$ everywhere.

\emph{Step 2 (Inductive step $\ell - 1 \to \ell$: overlap invariants, cross-attention, and cloud evolution).}
Assume the transformation laws hold at block $\ell-1$, including invariant edge scalars $\mathbf{w}_{mn}$ and polar edge vectors $\mathbf{B}_{mn}$. Distances and neighbor sets are unchanged. Thus $\mathbf{d}_{mn}$ and $\tilde{\mathbf{u}}_{mn}$ transform by $\mathbf{Q}$, and $\mathbf{S}=\boldsymbol{\Sigma}_{mn}$ transforms to $\mathbf{S}^{\prime}=\mathbf{Q}\mathbf{S}\mathbf{Q}^\top$. Since $(\det\mathbf{Q})^2=1$, $D(\mathbf{S}^{\prime})=D(\mathbf{S})$. The product rule for adjugates and $\operatorname{adj}(\mathbf{Q})=(\det\mathbf{Q})\mathbf{Q}^\top$ give $\operatorname{adj}(\mathbf{S}^{\prime})=\mathbf{Q}\operatorname{adj}(\mathbf{S})\mathbf{Q}^\top$ even for singular $\mathbf{S}$. Hence $\mathbf{A}(\mathbf{S}^{\prime})=\mathbf{Q}\mathbf{A}(\mathbf{S})\mathbf{Q}^\top$. The quadratic forms, traces, and all six features in \cref{eq:overlap} are invariant, as are $I^{(0)}, I^{(1)}, I^{(2)}$. Because $\mathbf{Q}(\mathbf{a}\times\mathbf{b}) = (\det\mathbf{Q})(\mathbf{Q}\mathbf{a}\times\mathbf{Q}\mathbf{b})$, each scalar triple product picks up $\det\mathbf{Q}$, and their pairwise products $s_{\mathrm{even},mn,c}$ carry $(\det\mathbf{Q})^2 = +1$, preserving exact reflection parity. Hence edge scalar embeddings and attention weights $\alpha_{mn,h}$ are invariant. Every basis vector and quadrupole summand in attention aggregation transforms by $\mathbf{Q}$ and $\mathbf{Q}(\cdot)\mathbf{Q}^\top$ (for any symmetric matrix $\mathbf{A}' = \mathbf{Q}\mathbf{A}\mathbf{Q}^\top$, $\operatorname{sym\_tl}(\mathbf{A}') = \mathbf{Q}\operatorname{sym\_tl}(\mathbf{A})\mathbf{Q}^\top$), bias-free channel mixing preserves these representations, and $\operatorname{RMSNorm}$ commutes with orthogonal left/conjugate multiplication because $\|\mathbf{Q}\mathbf{X}_m\|_F = \|\mathbf{X}_m\|_F$ and $\|\mathbf{Q}\mathbf{X}_m\mathbf{Q}^\top\|_F = \|\mathbf{X}_m\|_F$. Finally, valence displacement increments transform by $\mathbf{Q}$, $\phi_{\mathrm{rad}}$ preserves equivariance, nuclear anchors keep $\boldsymbol{\mu}_{i,0}' = \mathbf{Q}\mathbf{R}_i + \mathbf{t}$, and $\boldsymbol{\Sigma}_m^{(\ell)\prime} = \mathbf{Q}\boldsymbol{\Sigma}_m^{(\ell)}\mathbf{Q}^\top$.

\emph{Step 3 (Energy invariance, conservative force equivariance, and momentum conservation).}
At readout ($L=6$), $\sigma_m^2 = \frac{1}{3}\operatorname{tr}(\boldsymbol{\Sigma}_m^{(L)})$, $\|\boldsymbol{\mu}_m^{(L)} - \boldsymbol{\mu}_m^{(0)}\|_2^2$, $\operatorname{erf}(r_{mn}/\sqrt{2\sigma_{mn}^2})/r_{mn}$, and damped dispersion terms (\cref{eq:long_range}) are $O(3) \ltimes \mathbb{R}^3$ invariants, so $E(\mathbf{R}', \mathbf{Z}) = E(\mathbf{R}, \mathbf{Z})$ identically. At differentiable configurations, the chain rule gives $\nabla_{\mathbf{R}_i}E(\mathbf{R},\mathbf{Z})=\mathbf{Q}^\top\nabla_{\mathbf{R}^{\prime}_i} E(\mathbf{R}^{\prime},\mathbf{Z})$, hence $\mathbf{F}^{\prime}_i=\mathbf{Q}\mathbf{F}_i$ for either sign of $\det\mathbf{Q}$. Differentiating along an arbitrary common translation gives $\sum_i\mathbf{F}_i=\mathbf{0}$. An infinitesimal rotation $\delta\mathbf{R}_i=\boldsymbol{\omega}\times\mathbf{R}_i$ gives $0=\delta E=-\boldsymbol{\omega}\cdot\sum_i\mathbf{R}_i\times\mathbf{F}_i$ for every $\boldsymbol{\omega}$, so the net torque also vanishes.
\end{proof}

These symmetries hold without rotational data augmentation or frame averaging. We used Lean~4 to verify covariance and regularized overlap identities, including the singular case, and the implications of energy symmetry for force equivariance and zero net force. On all $50{,}195$ SPICE test frames, the epoch-$64$ checkpoint never reached the $10^{-8}$ floor in FP32. The minimum raw determinants were $8.52\times10^{-5}$ across $21{,}725{,}284$ individual cloud covariances and $0.132$ across $956{,}273{,}904$ directed pair sums.

\section{Training and Computational Efficiency}
\label{app:protocols_compute}

\paragraph{Training and validation}
We trained in FP32 with TF32 disabled. At initialization we checked rotations and reflections (errors of order $10^{-6}$ in FP32 and $10^{-15}$ in FP64) and verified gradient flow through all trainable parameters. Standard \methodk{1} has $4{,}994{,}168$ active parameters out of $5{,}053{,}668$ allocated. The QM7-X pair readout adds $96$ to both counts. Across seeds $0$--$2$ on fixed MD22, Chignolin, and full-data QM7-X splits, all held-out predictions were finite.

We used AdamW with weight decay $0.005$ for single molecules and $0.001$ for QM7-X and SPICE, exempting linear energy readouts. We clipped gradients adaptively at $2.5$ standard deviations (Winsorized on SPICE) and updated the exponential moving average (EMA) only after valid steps. We skipped batches with nonfinite losses or gradients. The recovery rule restores EMA weights and clears optimizer momentum after five consecutive skips on QM7-X or three on SPICE. On SPICE it also lowers the learning rate. Before validation, we calibrated the EMA energy offset and applicable readout scales on training batches.

\paragraph{Data and schedules}
MD22 and Chignolin used an effective batch size of $4$, a $10$-epoch warmup to $10^{-3}$ and cosine decay to $10^{-6}$. The second loss stage raised $\lambda_E$ from $1.5$ to $3.0$ and changed EMA decay from $0.9995$ to $0.995$, with $\lambda_F=200$ throughout.
\begin{itemize}
  \item \textbf{MD22.} We used the Chmiela sample budgets with the MACE $95/5$ training/validation split (seed $123$) and tested on all remaining frames. We scheduled approximately $190{,}000$ updates per system and $285{,}000$ on Ac-Ala3-NHMe.
  \item \textbf{Chignolin.} A fixed $7{:}1{:}2$ partition (split seed $1$) gave $6{,}680$ training, $954$ validation, and $1{,}909$ test frames. Accumulating two microbatches of two yielded $190{,}380$ updates over $114$ epochs. We used CODATA conversions ($1\;\text{kcal/mol}=43.364115\;\text{meV}$).
  \item \textbf{QM7-X.} Following the SpookyNet/SO3krates protocol, we withheld all $10{,}100$ frames of the $25$ unseen graphs before sampling $3.6$M training, $360{,}000$ validation, and $10{,}100$ known-molecule test frames (split seed $123$). Both configurations used sigmoid-gated readouts and an interatomic pair term. The full model used $\varepsilon_{vq}=0.002$, a soft ceiling on the isotropic scale with a knee at $3.70\;\angstrom{}$, and batches of up to $850$ atoms ($1{,}450$ at evaluation). The learning rate warmed up to $8\times10^{-4}$ over one epoch and decayed to $10^{-5}$ by epoch $8$, with multiple validation checks during that epoch. For epochs $7$--$8$, $\lambda_E$ rose from $1$ to $4$ and EMA decay fell from $0.9999$ to $0.9998$, with $\lambda_F=250$ throughout.

  For the $100$k subset we stratified by graph and retained chlorine-containing structures. This run used seed $0$, normalization mixing $\rho=0.1$, no scale ceiling, and EMA decay $0.9995\to0.9992$. We selected epoch $20$ by validation score.
  \item \textbf{SPICE-MACE-OFF.} Before fitting atomic reference energies in double precision, we removed $25$ training geometries shared with the test set and $267$ duplicates. The split (seed $123$) contains $903{,}166$ training, $47{,}546$ validation, and $50{,}195$ test frames across ten elements ($3$--$150$ atoms, training mean $30.95$). We used distributed data parallel training on two RTX~5090 GPUs. At epoch $33$, we resumed on another dual-RTX~5090 system using an optimized implementation of the same architecture and equations. The final $32$ epochs averaged $1.56\;\text{h/epoch}$. We packed up to $88$ graphs, $1{,}650$ atoms, and $145{,}000$ cloud pairs per GPU with $\varepsilon_{vq}=0.025$.

  We trained for four $16$-epoch cycles. Each continuation loaded the preceding cycle's final weights, AdamW moments, EMA, and gradient clipping state. Each cycle used one epoch of linear warmup and $15$ epochs of cosine decay. Peak learning rates were $(8,2.5,1.8,1)\times10^{-4}$ and final rates were $(10,5,3,2)\times10^{-6}$, respectively. Warmup began at $1.6\times10^{-5}$ in the first cycle and at the preceding final rate thereafter. For the last three epochs of each cycle, $\lambda_E$ rose from $2$ to $8$ and EMA decay fell from $0.9998$ to $0.9995$, with $\lambda_F=200$ throughout. SPICE and transfer use the same seed-$0$, epoch-$64$ checkpoint unless stated otherwise. The \methodk{0} ablation used pure block RMS normalization ($\rho=0$) after $24$ validation frames with short H--H distances produced nonfinite predictions at $\rho=0.15$. We used $\rho=0.15$ for \methodk{1} and \methodk{2}.
\end{itemize}

\paragraph{Implementation}
Conservative force training requires mixed second derivatives of the energy. We fuse sparse message passing and both backward passes using deterministic segmented reductions and analytical derivatives for covariance solves, normalization, radial gates, and Coulomb screening. These kernels accelerate training by $1.60$--$1.75\times$ on RTX~5090 GPUs. With seed $2$, the final Chignolin epoch took $864.4$ s and full-data QM7-X averaged $4.58$ h per epoch.

At inference we reuse per-cloud source and destination projections, add the radial term and bias before SiLU, and tile message gradients in blocks of $16{,}384$ edges on large graphs. The last block skips unused edge states.

\paragraph{Long-range cost}
The fused operator in \cref{eq:long_range} processes all interatomic cloud pairs in tiles using $O(M_b)$ memory. Switching this term on and off at fixed width (\cref{tab:si_lr_scaling}) gives a maximum runtime share of $4.3\%$ and a maximum peak-memory increase of $0.13$ MiB. For \methodk{1} the share stays below $1\%$ at $N\geq370$.

\begin{table}[!htb]
  \caption{Separate long-range ablation on an idle RTX~5090. Each pair uses freshly initialized weights and $25$ warm-ups followed by $120$ synchronized single-structure energy and force evaluations. Differences compare the two runs within each row.}
  \label{tab:si_lr_scaling}
  \centering
  \begin{small}
      \setlength{\tabcolsep}{3pt}
      \resizebox{\textwidth}{!}{%
      \begin{tabular}{@{}llrrrrrrrr@{}}
        \toprule
        Variant & System ($N$ atoms) & \shortstack[r]{Clouds\\$M$} & $|\mathcal{P}_{\mathrm{inter}}|$ & \shortstack[r]{Local edges\\($<5.5\;\angstrom{}$)} & \shortstack[r]{With $E_{\mathrm{lr}}$\\(ms)} & \shortstack[r]{Without $E_{\mathrm{lr}}$\\(ms)} & \shortstack[r]{$\Delta t$\\(ms)} & \shortstack[r]{Share\\(\%)} & \shortstack[r]{Extra VRAM\\(MiB)} \\
        \midrule
        \methodk{0} & Ac-Ala3-NHMe (42) & 42 & 861 & 562 & 20.73 & 20.34 & $+0.39$ & $1.9\%$ & $0.00$ \\
        \methodk{0} & Chignolin (166) & 166 & 13,695 & 2,387 & 26.09 & 24.96 & $+1.13$ & $4.3\%$ & $-0.01$ \\
        \methodk{0} & Nanotube (370) & 370 & 68,265 & 10,010 & 25.65 & 25.15 & $+0.50$ & $1.9\%$ & $-0.21$ \\
        \methodk{0} & Crambin (637) & 637 & 202,566 & 16,515 & 32.62 & 31.87 & $+0.74$ & $2.3\%$ & $+0.13$ \\
        \methodk{0} & Ubiquitin (1,231) & 1,231 & 757,065 & 32,960 & 60.05 & 58.99 & $+1.07$ & $1.8\%$ & $-0.01$ \\
        \midrule
        \methodk{1} & Ac-Ala3-NHMe (42) & 84 & 3,444 & 2,301 & 22.18 & 21.78 & $+0.40$ & $1.8\%$ & $-0.01$ \\
        \methodk{1} & Chignolin (166) & 332 & 54,780 & 9,767 & 25.83 & 25.24 & $+0.59$ & $2.3\%$ & $-0.03$ \\
        \methodk{1} & Nanotube (370) & 740 & 273,060 & 40,662 & 73.01 & 73.36 & $-0.35$ & $-0.5\%$ & $-0.11$ \\
        \methodk{1} & Crambin (637) & 1,274 & 810,264 & 66,895 & 120.21 & 119.59 & $+0.62$ & $0.5\%$ & $+0.12$ \\
        \methodk{1} & Ubiquitin (1,231) & 2,462 & 3,028,260 & 133,260 & 243.79 & 242.18 & $+1.61$ & $0.7\%$ & $-0.02$ \\
        \midrule
        \methodk{2} & Nanotube (370) & 1,110 & 614,385 & 91,300 & 162.79 & 162.57 & $+0.22$ & $0.1\%$ & $-0.11$ \\
        \methodk{2} & Crambin (637) & 1,911 & 1,823,094 & 150,807 & 273.53 & 272.28 & $+1.25$ & $0.5\%$ & $+0.12$ \\
        \methodk{2} & Ubiquitin (1,231) & 3,693 & 6,813,585 & 300,894 & 548.78 & 538.58 & $+10.21$ & $1.9\%$ & $-0.02$ \\
        \bottomrule
      \end{tabular}}
  \end{small}
\end{table}

\paragraph{Architectural ablations}
\Cref{fig:ablation}b compares valence cloud counts across datasets, and panel~d isolates individual components on MD22 Ac-Ala3-NHMe ($79{,}109$ held-out frames, $200$ epochs). We adjusted the scalar feed-forward width to match the active parameter count of \methodk{1} within $0.05\%$ (\cref{tab:si_ablation_numeric}). Pinning the valence centers to the nuclei increased the number of batches skipped for nonfinite gradients by a factor of $3.4$ across seeds $0$--$2$.

\begin{table}[!htb]
  \caption{Parameter-matched architectural ablations and transfer results. MD22 reports mean $\pm$ s.d.\ across three seeds. SPICE-MACE-OFF and 3B-69 use seed~$0$. Energy MAE (E) is in meV for MD22 and meV/atom for SPICE. Force MAE (F) is in meV/\angstrom{}. Macro-7 averages the seven subsets equally. Weighted averages use frame counts for E and force-component counts for F.}
  \label{tab:si_ablation_numeric}
  \centering
  \footnotesize
  \setlength{\tabcolsep}{3pt}
  \begin{minipage}[t]{0.48\textwidth}
    \begin{tabular*}{\linewidth}[t]{@{\extracolsep{\fill}}lcc@{}}
      \toprule
      \multicolumn{3}{@{}l}{\textbf{MD22 Ac-Ala3-NHMe}} \\
      \midrule
      Variant & E & F \\
      \midrule
      \methodk{0} (nuclear ellipsoids) & $2.06 \pm 0.01$ & $\mathbf{2.12 \pm 0.03}$ \\
      \methodk{1} (default) & $\mathbf{2.02 \pm 0.01}$ & $2.15 \pm 0.03$ \\
      \methodk{2} (two valence clouds) & $2.04 \pm 0.04$ & $2.28 \pm 0.09$ \\
      \midrule
      Pinned \methodk{1} & $2.07 \pm 0.02$ & $2.21 \pm 0.09$ \\
      Isotropic \methodk{1} & $2.08 \pm 0.02$ & $2.39 \pm 0.14$ \\
      No overlap & $2.06 \pm 0.06$ & $2.35 \pm 0.23$ \\
      No long-range term & $2.10 \pm 0.10$ & $2.41 \pm 0.27$ \\
      No $8$-shell edge basis & $2.04 \pm 0.02$ & $2.33 \pm 0.13$ \\
      No $4$-body triple product & $2.03 \pm 0.01$ & $2.19 \pm 0.04$ \\
      \bottomrule
    \end{tabular*}
  \end{minipage}\hfill
  \begin{minipage}[t]{0.48\textwidth}
    \begin{tabular*}{\linewidth}[t]{@{\extracolsep{\fill}}lccccc@{}}
      \toprule
      \multicolumn{2}{@{}l}{\textbf{SPICE-MACE-OFF}} & \multicolumn{2}{c}{Macro-7} & \multicolumn{2}{c@{}}{Weighted} \\
      \cmidrule(lr){3-4}\cmidrule(l){5-6}
      Variant & Epochs & E & F & E & F \\
      \midrule
      \methodk{0} & $16$ & $0.142$ & $3.94$ & $0.184$ & $5.37$ \\
      \methodk{1} & $16$ & $0.127$ & $3.67$ & $0.174$ & $5.30$ \\
      \methodk{2} & $16$ & $\mathbf{0.120}$ & $\mathbf{3.66}$ & $\mathbf{0.166}$ & $\mathbf{5.24}$ \\
      \midrule
      \methodk{0} & $32$ & $0.115$ & $3.34$ & $0.148$ & $4.71$ \\
      \methodk{1} & $32$ & $\mathbf{0.105}$ & $\mathbf{3.16}$ & $\mathbf{0.142}$ & $\mathbf{4.66}$ \\
      \midrule
      \multicolumn{6}{@{}l}{\textbf{3B-69 transfer} after $32$ SPICE epochs} \\
      \midrule
      \multicolumn{2}{@{}l}{MAE (kcal/mol)} & \multicolumn{1}{c}{\methodk{0}} & \multicolumn{1}{c}{\methodk{1}} & \multicolumn{2}{c@{}}{Reduction} \\
      \multicolumn{2}{@{}l}{Three-body energy} & $0.12565$ & $\mathbf{0.08458}$ & \multicolumn{2}{c@{}}{$32.7\%$} \\
      \bottomrule
    \end{tabular*}
  \end{minipage}
\end{table}

\paragraph{Inference protocol}
Each evaluation in \cref{fig:scaling_cost}a included neighbor construction, energy evaluation, and force differentiation on one RTX~5090 in FP32 with TF32 disabled. Each run comprised $25$ warm-ups and $120$ synchronized measurements. For all three \method{} variants and MACE, we varied the model order across six rounds and ran each model in a separate process. We report the median of $720$ latencies and the median of six peak memory measurements. In a separate PyTorch~2.11 comparison on solvated Chignolin, \methodk{0} took $81.8$ ms versus $283.5$ ms for DPA4-Air ($3.46\times$).

In order of increasing size, the systems are aspirin, Ac-Ala3-NHMe, buckyball-catcher, Chignolin, the nanotube, crambin (1EJG), ubiquitin (1D3Z), and solvated Chignolin. For the first six, we batched $16$, $16$, $4$, $4$, $2$, and $2$ copies of each structure, respectively. For each model, we timed $30$ batches after eight warm-ups per round and computed throughput from the median per-structure time across rounds. \Cref{tab:si_pareto_baselines} counts trainable parameters in the timed implementations. \Cref{tab:md22} gives the counts reported for the accuracy baselines.

\paragraph{QM7-X timing}
For \cref{fig:scaling_cost}b we timed the full-data seed-$0$ checkpoint and baselines on the same $100$ frames per split, stratifying by atom count for known molecules and sampling four frames per unseen graph. We took the median latency for each frame and the weighted median across frames. SO3krates used zero initial spherical harmonic coordinates and unscaled weights. Its timings include CPU neighbor construction and JAX JIT execution. We measured peak JAX allocation.

\begin{table}[!htb]
  \caption{Additional timings for \cref{fig:scaling_cost}a. Atom-count columns give single-structure latency (ms) / peak memory (GiB). Parameter counts are in millions. $B{=}16$ gives ms per Ac-Ala3-NHMe peptide. Dots indicate unavailable timings and OOM denotes out of memory. The lower block uses PyTorch~2.7.1 except DPA4-Air (2.11).}
  \label{tab:si_pareto_baselines}
  \centering
  \setlength{\tabcolsep}{3pt}
  \resizebox{\textwidth}{!}{%
    \begin{tabular}{@{}lrrrrrrrrrr@{}}
        \toprule
        Model & Params & 21 & 42 & 148 & 166 & 370 & 637 & 1,231 & 2,002 & $B{=}16$ \\
        \midrule
        \multicolumn{11}{l}{\textit{PyTorch 2.7.1, CUDA 12.8}} \\
        GotenNet-S & 1.95 & 9.3 / 0.10 & 9.2 / 0.21 & 9.5 / 0.77 & 9.6 / 0.72 & 21.3 / 2.56 & 36.2 / 4.28 & 75.4 / 8.38 & 128.2 / 14.23 & 1.34 \\
        MACE-OFF23(S) & 0.69 & 6.2 / 0.04 & 6.2 / 0.05 & 6.3 / 0.14 & 7.9 / 0.15 & 8.0 / 0.36 & 8.2 / 0.60 & 14.5 / 1.13 & 23.8 / 1.86 & 0.44 \\
        MACE-OFF23(M) & 1.43 & 9.8 / 0.07 & 10.0 / 0.13 & 10.0 / 0.43 & 10.0 / 0.42 & 18.7 / 1.30 & 32.4 / 2.19 & 61.2 / 4.26 & 102.3 / 7.16 & 1.53 \\
        MACE-OFF23(L) & 4.71 & 11.6 / 0.18 & 11.7 / 0.39 & 23.2 / 1.50 & 23.5 / 1.48 & 72.5 / 4.73 & 122.3 / 7.97 & 237.9 / 15.58 & OOM & 5.74 \\
        MACELES-OFF & 1.89 & 8.8 / 0.07 & 8.9 / 0.14 & 11.2 / 0.47 & 11.5 / 0.49 & 26.6 / 1.47 & 41.0 / 2.40 & 77.4 / 4.61 & 132.2 / 7.88 & 2.88 \\
        \midrule
        \multicolumn{11}{l}{\textit{PyTorch 2.11, CUDA 13.0, paired with DPA4-Air (OMol25-100M, DeePMD-kit 3.2.1)}} \\
        \textbf{\methodk{0}} & 4.99 & 23.1 / 0.07 & 23.5 / 0.10 & 23.2 / 0.29 & 23.7 / 0.26 & 30.9 / 0.89 & 27.4 / 1.40 & 49.1 / 2.68 & 81.8 / 4.53 & 1.56 \\
        \textbf{\methodk{1}} & 4.99 & 25.3 / 0.11 & 25.4 / 0.25 & 26.5 / 1.08 & 32.2 / 0.92 & 57.2 / 3.25 & 93.1 / 5.47 & 187.2 / 10.84 & 325.6 / 16.72 & 3.33 \\
        \textbf{\methodk{2}} & 5.00 & 26.0 / 0.18 & 35.2 / 0.49 & 38.5 / 1.98 & 35.7 / 1.81 & 121.1 / 7.02 & 207.0 / 11.47 & 420.9 / 21.55 & OOM & 6.92 \\
        \midrule
        \multicolumn{11}{l}{\textit{JAX 0.12.1, mlff 0.3.0}} \\
        SO3krates F132 & 0.61 & \multicolumn{8}{c}{Across eight systems: $0.95$--$14.10$ ms / $0.49$--$1.38$ GiB} & $\cdot$ \\
        SO3krates F264 & 2.28 & \multicolumn{8}{c}{Across eight systems: $1.43$--$26.01$ ms / $0.49$--$2.45$ GiB} & $\cdot$ \\
        \bottomrule
    \end{tabular}}
  \par\smallskip
  \footnotesize
  \begin{tabular*}{\textwidth}{@{\extracolsep{\fill}}lrrlrrlrr@{}}
    Model & Params & $B{=}16$ & Model & Params & $B{=}16$ & Model & Params & $B{=}16$ \\
    \cmidrule(r){1-3}\cmidrule(lr){4-6}\cmidrule(l){7-9}
    \textbf{\methodk{0}} & 4.99 & 1.56 & Equiformer & 3.50 & 9.17 & PaiNN & 1.16 & 0.42 \\
    \textbf{\methodk{1}} & 4.99 & 3.71 & ViSNet (MD22) & 9.82 & 5.76 & SchNet & 0.46 & 0.22 \\
    \textbf{\methodk{2}} & 5.00 & 7.78 & ViSNet (Chig.) & 1.69 & 0.84 & SpookyNet & 3.70 & 1.43 \\
    MACE & 4.15 & 4.98 & GotenNet-B & 11.51 & 4.53 & eSEN-3.2M & 3.23 & 1.57 \\
    DPA4-Air & 5.17 & 2.62 & TorchMD-Net & 1.34 & 0.77 & eSEN-6.5M & 6.26 & 2.70 \\
    \bottomrule
  \end{tabular*}
\end{table}

\section{Physical Interpretation and Extensions}
\label{app:lr_analysis}

\paragraph{Charge channels}
On $42{,}698$ SPICE clouds (epoch $32$), one mode captured $95.9\%$ of weighted charge variance (effective rank $1.27$). Element and cloud type explained $74.9\%$ of charge variance on average across channels. Valence clouds carried $2.0$--$2.5$ times the RMS charge magnitude of nuclear clouds on oxygen and halogens. The magnitudes were similar on carbon, and nuclear clouds dominated on hydrogen.

On QM7-X, the effective rank was $1.44\pm0.11$ across seeds. Eight modes captured $99.9\%$ of charge variance ($99.7\%$ on SPICE). Moving from one to $16$ modes cut dipole MAE on unseen graphs by $25.9\%$.

\paragraph{Fragment neutrality}
Beyond local interaction range, whole-graph centering gives rigid monomers opposite charges $\tilde Q_{A,c}=-\tilde Q_{B,c}=\frac{M_A M_B}{M_A+M_B}(\bar q_{A,c}-\bar q_{B,c})/\sqrt{C_{\mathrm{lr}}}$ and constant intramolecular energy shifts. At SPICE epoch $32$, per-monomer centering at inference reduced the mean absolute offset at $100\;\angstrom{}$ over $48$ S66 heterodimers from $0.45$ to $0.002\;\text{meV}$. Beyond-cutoff MAE rose from $0.083$ to $0.088\;\text{kcal/mol}$ and full S66x8 RMSE from $0.213$ to $0.359\;\text{kcal/mol}$. Switching rules at $5.5\;\angstrom{}$ introduced a mean energy jump of $0.41\;\text{meV}$ (maximum $2.13$).

\paragraph{Possible extensions}
Element-specific $k$ preserves equivariance. When half the atoms are hydrogen, assigning one mobile cloud per heavy atom reduces the leading pair count by $44\%$ relative to uniform $k=1$.

For net charge $Q_{\mathrm{tot},b}$, inverse hardness $w_m=\eta_m^{-1}>0$ gives the first-channel projection \citep{ibrahim2026ples}
\begin{equation}
  \tilde{q}_{m,1} = q_{m,1} - w_m\frac{\sum_{n\in\mathcal{M}_b} q_{n,1} - Q_{\mathrm{tot},b}}{\sum_{n\in\mathcal{M}_b} w_n}.
\end{equation}
Other channels stay neutral. For $q_{m,1}=-\chi_m/\eta_m$ this solves diagonal charge equilibration (QEq). Full QEq minimizes $\boldsymbol{\chi}^\top\mathbf q+\tfrac12\mathbf q^\top\mathbf J\mathbf q$ subject to $\mathbf 1^\top\mathbf q=Q_{\mathrm{tot},b}$ \citep{ko2021fourth}. In $\mathbf J=\mathbf K+\operatorname{diag}(\eta_m)$, $K_{mn}=\operatorname{erf}(r_{mn}/\sqrt{2(\sigma_m^2+\sigma_n^2)})/r_{mn}$ includes same-atom pairs. We take the continuous limit at coincidence, so $K_{mm}=1/(\sqrt{\pi}\sigma_m)$. The Coulomb quadratic form weights the squared Fourier amplitude of the charge density by $4\pi/\|\mathbf k\|^2\ge0$. Positive hardness therefore makes $\mathbf J$ positive definite and the solution unique.

Periodic cells could use particle mesh Ewald sums \citep{loche2025torchpme,cheng2025les} and virial stress from joint strain derivatives of the cell and coordinates.

\FloatBarrier
\Needspace{39\baselineskip}
\section{Supplementary Experimental Results}
\label{app:results}

\paragraph{MD22 and Chignolin}
\Cref{tab:si_md22_chig} reports individual seeds. For $k=0,1,2$, Chignolin energy MAEs were $12.93\pm2.33$, $10.34\pm0.68$, and $9.80\pm0.32\;\text{meV}$. Force MAEs were $5.30\pm0.13$, $5.13\pm0.07$, and $5.12\pm0.16\;\text{meV/\angstrom{}}$ (mean $\pm$ s.d.). On a $1\;\angstrom{}$ grid of Asp3 O--Gly7 N and Glu5 O--Thr8 N distances, the $61$ bins below Equiformer-LSRM's overall force MAE contain $1{,}908$ of $1{,}909$ frames.

\begin{table}[!htb]
  \caption{Per-seed held-out test MAE and RMSE across all seven MD22 systems and Chignolin for \methodk{1}.}
  \label{tab:si_md22_chig}
  \centering
  \begin{small}
      \setlength{\tabcolsep}{3pt}
      \resizebox{\textwidth}{!}{%
      \begin{tabular}{@{}lcrrrrrr@{}}
        \toprule
        System ($N$ atoms) & Seed & \shortstack[r]{Test\\frames} & \shortstack[r]{Best\\epoch} & \shortstack[r]{E MAE\\(meV)} & \shortstack[r]{E RMSE\\(meV)} & \shortstack[r]{F MAE\\(meV/\angstrom{})} & \shortstack[r]{F RMSE\\(meV/\angstrom{})} \\
        \midrule
        Ac-Ala3-NHMe (42) & 0 & 79,109 & 199 & 2.01 & 2.54 & 2.13 & 3.31 \\
        Ac-Ala3-NHMe (42) & 1 & 79,109 & 198 & 2.01 & 2.55 & 2.13 & 3.32 \\
        Ac-Ala3-NHMe (42) & 2 & 79,109 & 197 & 2.03 & 2.57 & 2.19 & 3.44 \\
        DHA (56) & 0 & 61,753 & 99 & 2.76 & 3.51 & 1.94 & 2.88 \\
        DHA (56) & 1 & 61,753 & 99 & 2.70 & 3.42 & 1.83 & 2.74 \\
        DHA (56) & 2 & 61,753 & 100 & 2.68 & 3.40 & 1.77 & 2.62 \\
        AT-AT (60) & 0 & 17,001 & 265 & 1.98 & 2.54 & 2.01 & 3.04 \\
        AT-AT (60) & 1 & 17,001 & 267 & 1.91 & 2.48 & 1.94 & 2.95 \\
        AT-AT (60) & 2 & 17,001 & 267 & 1.94 & 2.50 & 1.94 & 2.97 \\
        Stachyose (87) & 0 & 19,272 & 98 & 2.98 & 3.78 & 2.22 & 3.10 \\
        Stachyose (87) & 1 & 19,272 & 100 & 2.96 & 3.76 & 2.16 & 3.04 \\
        Stachyose (87) & 2 & 19,272 & 100 & 2.92 & 3.71 & 2.06 & 2.89 \\
        AT-AT-CG-CG (118) & 0 & 8,153 & 395 & 2.87 & 3.68 & 2.20 & 3.38 \\
        AT-AT-CG-CG (118) & 1 & 8,153 & 399 & 2.88 & 3.72 & 2.15 & 3.32 \\
        AT-AT-CG-CG (118) & 2 & 8,153 & 393 & 2.84 & 3.68 & 2.14 & 3.30 \\
        Buckyball-catcher (148) & 0 & 5,502 & 1269 & 11.64 & 15.21 & 2.49 & 3.93 \\
        Buckyball-catcher (148) & 1 & 5,502 & 1299 & 10.26 & 13.99 & 2.41 & 3.79 \\
        Buckyball-catcher (148) & 2 & 5,502 & 1336 & 9.93 & 13.68 & 2.76 & 4.41 \\
        Double-walled nanotube (370) & 0 & 4,232 & 995 & 24.16 & 50.42 & 7.74 & 13.84 \\
        Double-walled nanotube (370) & 1 & 4,232 & 977 & 24.35 & 55.79 & 8.52 & 15.14 \\
        Double-walled nanotube (370) & 2 & 4,232 & 977 & 23.14 & 49.29 & 7.86 & 14.10 \\
        \midrule
        Chignolin (166) & 0 & 1,909 & 111 & 9.64 & 14.46 & 5.05 & 11.34 \\
        Chignolin (166) & 1 & 1,909 & 114 & 11.00 & 16.00 & 5.18 & 11.72 \\
        Chignolin (166) & 2 & 1,909 & 114 & 10.38 & 15.16 & 5.17 & 11.79 \\
        \bottomrule
      \end{tabular}}
  \end{small}
\end{table}

\FloatBarrier
\Needspace{12\baselineskip}
\paragraph{QM7-X}
The $100$k model gave finite predictions on all $20{,}200$ test frames used for \cref{tab:si_qm7x_seeds}.

\begin{table}[!htb]
  \caption{QM7-X test errors for \methodk{1} trained on $3.6$ million frames. Energy is in meV and force in meV/\angstrom{}.}
  \label{tab:si_qm7x_seeds}
  \centering
  \begin{small}
      \setlength{\tabcolsep}{3pt}
      \resizebox{\textwidth}{!}{%
      \begin{tabular}{lrrrrrrrr}
        \toprule
        & \multicolumn{4}{c}{Known molecules} & \multicolumn{4}{c}{Unseen graphs} \\
        \cmidrule(lr){2-5}\cmidrule(lr){6-9}
        Seed & E MAE & E RMSE & F MAE & F RMSE & E MAE & E RMSE & F MAE & F RMSE \\
        \midrule
        0 & 4.21 & 6.35 & 3.53 & 7.97 & 4.64 & 6.78 & 4.46 & 9.39 \\
        1 & 3.11 & 5.36 & 3.58 & 8.62 & 3.81 & 5.93 & 4.60 & 9.47 \\
        2 & 2.89 & 5.16 & 3.09 & 7.96 & 3.30 & 4.81 & 4.08 & 8.68 \\
        \midrule
        Mean $\pm$ s.d. & $3.40 \pm 0.71$ & $5.62 \pm 0.63$ & $3.40 \pm 0.27$ & $8.18 \pm 0.37$ & $3.91 \pm 0.68$ & $5.84 \pm 0.99$ & $4.38 \pm 0.27$ & $9.18 \pm 0.43$ \\
        \bottomrule
      \end{tabular}}
  \end{small}
\end{table}

\paragraph{Dipole readout}
We fitted $\hat{\mathbf d}=\sum_{c=1}^{16}a_c\sum_m\tilde q_{m,c}(\boldsymbol{\mu}_m-\mathbf r_0)$ to PBE0 dipoles \citep{hoja2021qm7x} on $100$k training frames using ridge regression with the penalty chosen on validation graphs. Each fitted probe used $16$ weights on frozen features. Mobile centers reduced conformational and vibrational MAEs by $18.1\%$ and $21.1\%$ relative to placing the same charges on nuclei (\cref{tab:si_qm7x_dipole}).

\begin{table}[!htb]
  \caption{Dipole MAE ($e\cdot\angstrom{}$) over $25$ unseen graphs or $10{,}100$ known-molecule frames. Conformational and vibrational errors use Kabsch alignment.}
  \label{tab:si_qm7x_dipole}
  \centering
  \setlength{\tabcolsep}{3pt}
  \resizebox{\textwidth}{!}{%
    \begin{tabular}{@{}lrrrrrrr@{}}
      \toprule
      & \multicolumn{6}{c}{Unseen molecules} & Known \\
      \cmidrule(lr){2-7}\cmidrule(l){8-8}
      Readout & Seed 0 & Seed 1 & Seed 2 & Mean $\pm$ s.d. & Conformational & Vibrational & Mean $\pm$ s.d. \\
      \midrule
      Zero dipole & 0.4915 & 0.4915 & 0.4915 & $0.4915$ & 0.2459 & 0.1637 & -- \\
      \textbf{Mobile clouds} & \textbf{0.0952} & \textbf{0.1003} & \textbf{0.0626} & $\mathbf{0.0860 \pm 0.0205}$ & $\mathbf{0.0567 \pm 0.0152}$ & $\mathbf{0.0429 \pm 0.0110}$ & $\mathbf{0.0749 \pm 0.0187}$ \\
      Nuclear centers & 0.1104 & 0.1059 & 0.0890 & $0.1018 \pm 0.0113$ & $0.0692 \pm 0.0107$ & $0.0544 \pm 0.0099$ & $0.0958 \pm 0.0089$ \\
      Backbone (first $16$) & 0.1636 & 0.1698 & 0.1549 & $0.1628 \pm 0.0075$ & $0.1081 \pm 0.0089$ & $0.0973 \pm 0.0087$ & $0.1492 \pm 0.0068$ \\
      Backbone (top-$16$ SVD) & 0.1461 & 0.1251 & 0.1075 & $0.1262 \pm 0.0193$ & $0.0893 \pm 0.0122$ & $0.0791 \pm 0.0112$ & $0.1133 \pm 0.0126$ \\
      \bottomrule
    \end{tabular}}
\end{table}

\begin{figure}[!htb]
  \centering
  \includegraphics[width=\linewidth]{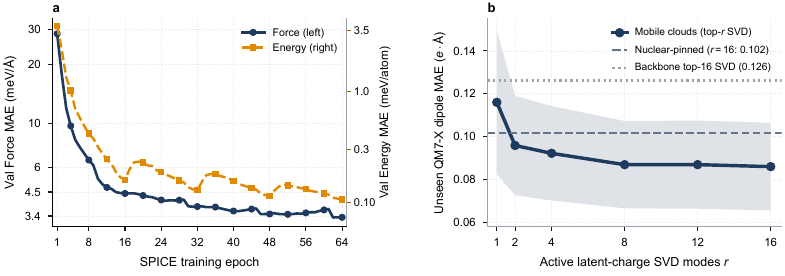}
  \caption{\textbf{(a)} SPICE-MACE-OFF validation MAEs over four $16$-epoch cycles ($297.76$ cumulative RTX~5090 GPU-hours). \textbf{(b)} QM7-X dipole MAE on $25$ unseen graphs versus the number of leading charge modes from training-set SVD (\cref{app:lr_analysis}). Shading shows one standard deviation across three seeds.}
  \label{fig:si_lr_audit}
\end{figure}

\FloatBarrier
\paragraph{SPICE-MACE-OFF validation and QM7-X dipoles}
Over $64$ epochs, validation MAE fell from $3.855$ to $0.106\;\text{meV/atom}$ for energy and from $28.56$ to $3.35\;\text{meV/\angstrom{}}$ for forces (\cref{fig:si_lr_audit}a). All SPICE validation predictions were finite. Evaluating the seven SPICE subsets took $118.2\;\text{s}$ for $4{,}655{,}418$ force components. Force RMSE was $110.10\;\text{meV/\angstrom{}}$ on PubChem versus $113.92$ for MACE-OFF23(L), and $2.56$--$7.01\;\text{meV/\angstrom{}}$ on the other six subsets. On QM7-X, eight charge modes bring the dipole MAE within $0.001\,e\cdot\angstrom{}$ of the full readout (\cref{fig:si_lr_audit}b).

\paragraph{Transfer to CCSD(T)/CBS interaction energies}
Against MACE-OFF23(L) and MACELES-OFF, respectively, \methodk{1} achieved lower S66x8 radial RMSE on $54$ and $55$ of $66$ complexes, lower S66a8 centered angular MAE on $55$ and $58$ of $66$, and lower 3B-69 MAE on $23$ and $20$ of $23$ crystals. We averaged errors by complex (eight geometries) or crystal (three trimers). A joint win in \cref{fig:transfer_physics} requires lower error than both baselines on the same system.

\Needspace{6\baselineskip}
On S66a8, \methodk{1} identified the minimum-energy orientation for $61/66$ complexes ($51/55$ with unique minima), with centered RMSE of $0.079$ and pairwise orientation-gap MAE of $0.085\;\text{kcal/mol}$. On 3B-69, Pearson $r$ reached $0.9943$ versus $0.8856$ for MACELES-OFF. Sign accuracy was $98.3\%$ for $|\Delta E_{3\mathrm B}|\geq0.05\;\text{kcal/mol}$.

\paragraph{Molecular dynamics}
All $18$ microcanonical trajectories in \cref{tab:si_dynamics} remained finite. The distance between the centers of mass of the $\mathrm{C}_{60}$ guest and its host stayed within $4.72$--$5.63\;\angstrom{}$.

\begin{table}[!htb]
  \caption{Microcanonical energy conservation (mean $\pm$ s.d.\ over three seeds). We used velocity Verlet for $20{,}000$ steps of $0.5$ fs at an initial $300$ K with zero net linear and angular momentum. We started from the first buckyball-catcher test frame and the lowest-energy Chignolin test frame (index $243$).}
  \label{tab:si_dynamics}
  \centering
  \small
  \begin{tabular*}{\linewidth}{@{\extracolsep{\fill}}llccc@{}}
    \toprule
    System & Model & \shortstack{Absolute drift\\(meV/atom/ps)} & $\sigma(E_{\mathrm{tot}})/\sigma(E_{\mathrm{kin}})$ & \shortstack{Peak $|\Delta E_{\mathrm{tot}}|$\\(meV/atom)} \\
    \midrule
    Buckyball-catcher & \methodk{0} & $0.00054\pm0.00025$ & $0.00660\pm0.00060$ & $0.076\pm0.005$ \\
    & \methodk{1} & $0.00041\pm0.00021$ & $0.00647\pm0.00033$ & $0.076\pm0.007$ \\
    & \methodk{2} & $0.00051\pm0.00043$ & $0.00604\pm0.00029$ & $0.071\pm0.001$ \\
    \midrule
    Chignolin & \methodk{0} & $0.00217\pm0.00130$ & $0.00581\pm0.00355$ & $0.219\pm0.131$ \\
    & \methodk{1} & $0.00256\pm0.00329$ & $0.00541\pm0.00238$ & $0.118\pm0.037$ \\
    & \methodk{2} & $0.00394\pm0.00341$ & $0.00886\pm0.00565$ & $0.146\pm0.080$ \\
    \bottomrule
  \end{tabular*}
\end{table}

For Ac-Ala3-NHMe we ran five replicas per \methodk{1} seed from distinct test frames at $500$ K using BAOAB Langevin integration ($\Delta t=0.5$ fs, $\tau=100$ fs). All $15$ replicas satisfied the $0.5\;\angstrom{}$ deviation threshold for all $41$ bonds over $300$ ps each ($4.5$ ns total). After discarding $10$ ps, we compared pair-distance densities with $85{,}109$ MD22 frames using $\sum_b|h_b-h_b^{\mathrm{ref}}|\Delta r$ with $0.02\;\angstrom{}$ bins over $[0,12]\;\angstrom{}$. The mean replica error was $0.0709\pm0.0165$ across seeds. Pooling all replicas gave $0.0589$, compared with $0.0528$ between reference halves.

\end{document}